\documentclass[journal]{IEEEtran}

\usepackage[T1]{fontenc}
\usepackage{amsmath,amsfonts,amssymb,amsthm,bbm}
\usepackage{commath}
\usepackage{mathtools}
\usepackage{thmtools}
\usepackage{bm}
\usepackage{graphicx}
\usepackage{booktabs}
\usepackage{xcolor}
\usepackage{url}
\usepackage{multirow}
\usepackage{pst-all}
\usepackage{pstricks}
\usepackage{pstricks-add}
\usepackage{pst-node}
\usepackage{pst-grad}
\usepackage{pst-plot}
\usepackage{pstricks-add}
\usepackage{pst-sigsys}
\usepackage{tikz-cd}
\usepackage{float}
\usepackage{setspace}           
\usepackage{xspace} 
\usepackage{enumitem}     %
\usepackage{algorithm}
\usepackage{algpseudocode}
\usepackage{hyperref}
\usepackage[bibstyle=ieee,citestyle=numeric-comp,url=false,doi=false,eprint=false]{biblatex}

\definecolor{red}{RGB}{153,0,0}
\definecolor{green}{RGB}{0,153,0}			
\definecolor{darkred}{RGB}{90,0,0}
\definecolor{darkgreen}{RGB}{0,90,0}
\definecolor{darkblue}{RGB}{0,0,90}			

\hypersetup{colorlinks,urlcolor=darkred,linkcolor=darkred,citecolor=darkgreen}

\definecolor{figred}{HTML}{9B1C1C}
\definecolor{figorange}{HTML}{D03801}
\definecolor{figgreen}{HTML}{046C4E}
\definecolor{figblue}{HTML}{1C64F2}
\definecolor{figgrey}{HTML}{7A7A7A}
\definecolor{figpurple}{HTML}{8E44AD}
\definecolor{figlightgreen}{HTML}{6AA392}
\definecolor{figcodep}{HTML}{75AE9E}
\definecolor{figcodem}{HTML}{E59273}
\usepackage{sansmath}
\makeatletter
\DeclareMathVersion{boldsans}
\SetSymbolFont{operators}{boldsans}{OT1}{\sfdefault}{b}{n}
\SetSymbolFont{letters}{boldsans}{OML}{cmm}{b}{it}
\SetSymbolFont{symbols}{boldsans}{OMS}{cmsy}{b}{n}
\SetMathAlphabet{\mathsfsl}{boldsans}{\sansmathencoding}{\sfdefault}{b}{sl}
\SetMathAlphabet{\mathrm}{boldsans}{\sansmathencoding}{\sfdefault}{b}{n}
\SetMathAlphabet{\mathsfbf}{boldsans}{\sansmathencoding}{\sfdefault}{b}{n}
\makeatother
\newcommand{\boldsansmath}{\sansmath\mathversion{boldsans}}
\newcommand{\figaxis}[1]{{\scriptsize\sffamily\bfseries\boldsansmath #1}}  %
\newcommand{\figtext}[2]{{\scriptsize\sffamily\sansmath\textcolor{#1}{#2}}}  %
\newcommand{\figkey}[4]{\psline[linecolor=#1,linewidth=0.8pt,#2](0,0)(0.5,0)%
  \psdot[linecolor=#1,fillcolor=#1,dotsize=3.2pt,dotstyle=#3](0.25,0)%
  \rput[l](0.62,0){\figtext{#1}{#4}}}
\newcommand{\figkeyline}[3]{\psline[linecolor=#1,linewidth=0.8pt,#2](0,0)(0.5,0)%
  \rput[l](0.62,0){\figtext{#1}{#3}}}

\newcommand{\figkeybox}[2]{\psframe[#1](0,-0.08)(0.36,0.08)%
  \rput[l](0.48,0){\figtext{black}{#2}}}

\newfloat{algorithm}{t}{lop}

\theoremstyle{plain}
\newtheorem{Theorem}{Theorem}

\newtheorem{Proposition}[Theorem]{Proposition}
\newtheorem{Lemma}[Theorem]{Lemma}

\theoremstyle{remark}
\newtheorem{remark}{Remark}

\newcommand{\mypar}[1]{\smallskip\noindent{\bf #1.}}
\newcommand{\R}{\mathbb{R}}
\newcommand{\tr}{\operatorname{tr}}
\newcommand{\range}{\operatorname{range}}
\newcommand{\Diag}{\operatorname{Diag}}  %

\begin{document}

\title{When Image-Optimal Measurements Discard Physics: Separation and Optimal Coded Exposures}

\author{Jo\~ao~F.~C.~Mota, Shubham~Saxena, and~Filipe~Vilela%
\thanks{J.~F.~C.~Mota and S.~Saxena are with the Institute of Sensors, Signals
and Systems, Heriot-Watt University, Edinburgh EH14 4AS, UK. F.~Vilela is with
the Institute of Chemical Sciences, Heriot-Watt University, Edinburgh EH14 4AS,
UK. Corresponding author: J.~F.~C.~Mota
(e-mail: j.mota@hw.ac.uk).}}

\maketitle

\begin{abstract}
Scientific cameras are designed for good images, yet they are increasingly used to
measure physical parameters, e.g., the viscosity of a liquid or thermal diffusivity.
For a linear sensor and a stationary Gaussian scene 
with a parameter that leaves a local trace in it, we compute in closed form
the amount of Fisher information retained by $\bm{K}$ image-optimal measurements.
When the parameter varies little across scenes, the fraction of the information
they retain is below $\bm{K/N}$, where $\bm{N}$ is the number of
image pixels: these measurements keep the spatial
frequencies where the scene varies most, whereas the parameter's information
lies mostly where the scene varies least. A micromirror camera counts each photon at
most once, with equal weight, so each value it digitizes (a read-out) loses
what distinguishes the photons it sums, which is how differently their arrival rates
respond to the parameter. We show that the best codes are binary masks that select
pixels and times by this response, and that splitting an exposure's pixels among
codes never adds information on a single parameter. In a simulated shaken
liquid of which only the relaxation time is unknown, such codes, if designed at its true
value, retain 46\% of the information on it with 6 read-outs, against 0.06\% for 6 video frames and at most
12\% for image-optimal codes. Codes that
integrate the weak form of candidate laws tell viscous from viscoelastic
liquids in 97\% of trials with 120 read-outs, against 55\% and 53\% for
fixed and random codes.
\end{abstract}


\section{Introduction}
\label{sec:intro} 

A camera filming a shaken vial records thousands of frames. Yet, the chemist
wants a single number, the viscosity of the liquid; or, if the liquid is
unfamiliar, the law relating its flow to the applied force. Standard practice
consists of two steps: first, record data that make good images; then,
estimate the physics from the images. We show that this practice can fail.
Specifically,
measurements that make good images can discard the information on a physical
parameter, whereas a few measurements designed for it retain that information.
The converse is known in special cases: differential dynamic microscopy and
dynamic Schlieren measure diffusivities from data that are never turned into
good images, as the optics scale each spatial frequency but not its
decay~\cite{Cerbino08-DifferentialDynamicMicroscopy,Croccolo06-UseOfDynamicSchlierenInterferometry}.

\mypar{Measuring for images}
Consider a sensor that takes $K$ linear measurements of a scene with $N$
pixels $(K < N)$. When the goal is the image, the best measurements are the
directions in which it varies the most, i.e., its $K$ principal components.
Such measurements underlie transform coding and feature-specific
imaging~\cite{Neifeld03-FeatureSpecificImaging}. They are also often used
implicitly when the goal is not the image, e.g., when estimating viscosity or
diffusivity from a camera whose resolution, optics, and frame rate are
optimized for image quality.

\mypar{Measuring for physical laws}
Experiment design and task-based imaging assert that the best
measurements depend on the goal. Namely, a parameter is best measured by
maximizing its Fisher
information~\cite{Goodwin77-DynamicSystemIdentification,Barrett95-ObjectiveAssessmentOfImageQualityII}.
Compressed representations that look good also trade off against those that
support classification~\cite{Fang24-TheRateDistortionPerceptionClassificationTradeoff}.
Physical laws, however, add two challenges: 1) they act over time, so their
traces in the data are often brief and local; and 2) they are often unknown.
Our goal is to answer the following questions:
\textit{Do measurements that are optimal for images also retain the
information on physical parameters?}
\textit{If not, which measurements do, and how few of them suffice?}

\subsection{Approach and Contributions}

We answer both questions rigorously for two sensor models, one idealized
(Gaussian scene) and another realistic (camera equipped with a micromirror
array), and illustrate the answers with simulations, including a shaken liquid. Our
contributions are:
\begin{itemize}[leftmargin=1.0em]
\item In Section~\ref{sec:separation}, we show that for a linear sensor and
  Gaussian scene, image quality and Fisher information score the measured
  subspace differently. For a parameter that leaves a local trace and varies
  little across scenes, we compute in closed form the fraction of the information that
  image-optimal measurements retain: it is at most the ratio of measurements to pixels. In contrast, designed
  measurements retain all of the information.
\item In Section~\ref{sec:budget}, we consider 
a camera with a micromirror array and show when read-outs lose
information. We prove the best codes are binary and select photons by their
score.
\item Sections~\ref{sec:weak}--\ref{sec:sim} simulate the observation of a
  shaken liquid with the model of Section~\ref{sec:budget}. The
  goal is to use the smallest number of
  read-outs to estimate the relaxation time of a viscoelastic liquid and
  to tell Newtonian from Maxwell liquids, which satisfy different
  physical laws. The simulations show that, with few read-outs, codes matched
  to the excitation tell the two liquids apart, whereas video, fixed codes, and random
  codes do not; and that codes designed from the score retain nearly half of the
  information on the relaxation time with $6$ read-outs, given a good guess of it.
\end{itemize}

\section{Related Work}
\label{sec:related}

\mypar{Experiment design and task-based imaging}
Optimal experiment design chooses excitations and sensors that make parameter
inference
precise~\cite{Mehra74-OptimalInputSignalsForParameterEstimationInDynamicSystems,Goodwin77-DynamicSystemIdentification,Ucinski05-OptimalMeasurementMethodsForDistributedParameterSystemIdentification,Manohar18-DataDrivenSparseSensorPlacementForReconstruction}
or tell competing laws
apart~\cite{Box67-DiscriminationAmongMechanisticModels}, but assumes known
laws and sensors that see the state. 
For instance, point-spread
functions and illumination patterns have been designed to maximize the Fisher information on the
position of a
molecule~\cite{Shechtman14-OptimalPointSpreadFunctionDesignFor3DImaging,Balzarotti17-NanometerResolutionImagingAndTrackingWithMinimalPhotonFluxes}.
Feature-specific, task-specific, compressive, and end-to-end imaging capture
the features most informative for a
task~\cite{Neifeld03-FeatureSpecificImaging,Neifeld07-TaskSpecificInformationForImagingSystemAnalysis,Davenport10-SignalProcessingWithCompressiveMeasurements,Sitzmann18-EndToEndOptimizationOfOpticsAndImageProcessing},
as MR fingerprinting does for tissue
parameters~\cite{Zhao19-OptimalExperimentDesignForMagneticResonanceFingerprinting}.
In contrast, we study parameters and laws that act over time, under the photon
budget of a micromirror camera.

\mypar{Measuring for a task versus for reconstruction}
The best measurements for a task differ from those for reconstruction. For
example, Fisher's discriminant may keep directions that principal components
discard~\cite{Fisher36-TheUseOfMultipleMeasurementsInTaxonomicProblems}, and
goal-oriented design reduces the uncertainty of a parameter rather than of the
whole
field~\cite{Attia18-GoalOrientedOptimalDesignOfExperimentsForLargeScaleBayesianLinearInverseProblems}.
For Gaussian mixtures at low noise,
\cite{Reboredo16-BoundsOnTheNumberOfMeasurementsForReliableCompressiveClassification,Renna14-ReconstructionOfSignalsDrawnFromAGaussianMixtureViaNoisyCompressiveMeasurements}
establish the number of measurements needed to classify and reconstruct a signal. We
quantify instead, at any noise level, how much information an image-optimal
design retains about a continuous
parameter. In linear Gaussian models, a statistic
retains all the Fisher information if and only if it is linearly
sufficient~\cite{Baksalary81-LinearTransformationsPreservingBestLinearUnbiasedEstimators},
which gives our Proposition~\ref{prop:separation}(a). Random compression in
white noise retains, on average, at most a fraction $K/N$ of
the Fisher information~\cite{Nielsen12-OnCompressedSensingAndTheEstimationOfContinuousParameters,Pakrooh15-AnalysisOfFisherInformationAndTheCramerRaoBoundAfterRandomCompression}.
Our contribution is the closed form for local traces in stationary scenes, its
limit when the parameter varies across scenes, and its counterpart under a
photon budget.

\mypar{Grouping and photon budgets}
Grouping samples loses Fisher
information~\cite{Kulldorff59-AProblemOfMaximumLikelihoodEstimationFromAGroupedSample}.
In compressed sensing with Poisson noise and flux-preserving constraints
[our budget (A) in Section~\ref{sec:budget}], the error bound for a sparse image grows, at a fixed
intensity, with the number of measurements, as each receives fewer
photons~\cite{Raginsky10-CompressedSensingPerformanceBoundsUnderPoissonNoise}.
This bound applies to a random matrix. In turn,
\cite{Wang13-DesignedMeasurementsForVectorCountData} designed binary codes for
Poisson counts that maximize mutual information,
under a prior.
For parameters, our Proposition~\ref{prop:budget} qualifies the
first finding: as information is proportional to photon count, more read-outs
never hurt an optimal design under budget (A), and information is lost only by merging photons whose scores differ
or by discarding them (Lemma~\ref{lem:loss}). Our optimal codes maximize Fisher
information under a photon budget, and Lemma~\ref{lem:kmeans} characterizes
them exactly.

\mypar{Laws from data, and fast signals with slow sensors}
Sparse regression over a library of candidate terms discovers laws from dense
data~\cite{Brunton16-DiscoveringGoverningEquationsFromDataBySparseIdentificationOfNonlinearDynamicalSystems,Rudy17-DataDrivenDiscoveryOfPartialDifferentialEquations};
its weak form integrates data against test
functions~\cite{Messenger21-WeakSINDy-GalerkinBasedDataDrivenModelSelection},
and correlation image sensors compute such integrals with fixed %
weights for known
equations~\cite{Ando09-AnExactDirectMethodOfSinusoidalParameterEstimationDerivedFromFiniteFourierIntegral}.
Coded strobing and programmable %
cameras capture fast periodic signals
with slow
sensors~\cite{Veeraraghavan11-CodedStrobingPhotography,Reddy11-P2C2-ProgrammablePixelCompressiveCamera},
and exponential analysis recovers decaying
oscillations below Nyquist~\cite{Cuyt20-HowToGetHighResolutionResultsFromSparseAndCoarselySampledData}.
We claim not sub-Nyquist capture, which retains much of the information in
our simulation, but that measurements designed from the Fisher score
retain far more of it, given a good guess of the parameters, with fewer read-outs and under
equal light, than image-optimal measurements.

\section{Linear Gaussian Separation}
\label{sec:separation}

We develop insight into how measuring for images differs from measuring for
physics in a simple setting: a linear sensor, a Gaussian scene, and parameters
that enter the scene linearly.

\subsection{Model and Problem Formulation}

Consider a scene $\bm{x} \in \R^N$, e.g., $N$ pixels of a frame or
samples of a signal over time, that depends linearly on $p$ physical parameters
$\bm{\theta} \in \R^p$ and varies randomly around them:
\begin{equation}
  \bm{x} = \overline{\bm{x}} + \bm{J}\bm{\theta} + \bm{n},
  \qquad \bm{n} \sim \mathcal{N}(\bm{0}, \bm{C}),
  \label{eq:scene}
\end{equation}
where $\overline{\bm{x}} \in \R^{N}$ is the baseline signal,
$\bm{J} \in \R^{N \times p}$ the sensitivity of the scene to the parameters,
and $\bm{C}$ the covariance of the scene variability, e.g., texture,
illumination, or motion that is unrelated to $\bm{\theta}$. The vector
$\bm{x}$ stacks the whole scene: a vectorized image
$\bm{x} = \mathrm{vec}(\bm{X})$, with $\bm{X} \in \R^{N_1 \times N_2}$ and
$N = N_1N_2$, a vectorized video, or a time series. 
Drawing a new $\bm{n}$, while keeping $\overline{\bm{x}}$, $\bm{J}$, and
$\bm{\theta}$ fixed, results in a new scene.
A linear sensor takes $K \le N$ measurements:
\begin{equation}
  \bm{y} = \bm{A}\bm{x} + \bm{\eta},
  \qquad \bm{A}\bm{A}^\top = \bm{I}_K,
  \qquad \bm{\eta} \sim \mathcal{N}(\bm{0}, \sigma^2\bm{I}_K),
  \label{eq:meas}
\end{equation}
with $\sigma^2 > 0$. The constraint $\bm{A}\bm{A}^\top = \bm{I}_K$, where
$\bm{I}_K \in \mathbb{R}^{K\times K}$ is the identity, models a
fixed light budget per measurement: each measurement collects a unit of signal
energy, and measurements do not reuse the same light. While this allows signed
weights, a photon-counting sensor is restricted to non-negative ones
(Section~\ref{sec:budget}). We assume $\bm{n}$ and $\bm{\eta}$ are independent. 

\mypar{Fisher information matrices}
Let $(\lambda_k, \bm{u}_k)$ be the eigenpairs of $\bm{C}$, with $\lambda_1 \geq
\cdots \geq \lambda_N \geq 0$. Then, $(\lambda_k+\sigma^2, \bm{u}_k)$ are
eigenpairs of $\bm{B} := \bm{C} + \sigma^2 \bm{I}_N \succ \bm{0}$.
If we measure all the pixels, i.e., $K = N$ and $\bm{A} = \bm{I}_N$
in~\eqref{eq:meas}, then $\bm{y} = \bm{x} + \bm{\eta}$ has covariance $\bm{B}$,
and the Fisher information matrix on $\bm{\theta}$~\cite{Kay93-FundamentalsOfStatisticalSignalProcessing-EstimationTheory}
is
\begin{align}
  \label{eq:fisher_full} 
  \bm{I}^\star = \bm{J}^\top \bm{B}^{-1} \bm{J}\,.
\end{align}
This is our reference, and it includes sensor noise. With $K < N$ measurements,
$\bm{y}$ is Gaussian with mean $\bm{A}(\overline{\bm{x}} + \bm{J}\bm{\theta})$
and covariance $\bm{A}\bm{C}\bm{A}^\top + \sigma^2\bm{I}_K =
\bm{A}\bm{B}\bm{A}^\top$. Thus, the Fisher information matrix on $\bm{\theta}$
is
\begin{equation}
  \bm{I}_{\bm{A}} =
  \bm{J}^\top\bm{A}^\top(\bm{A}\bm{B}\bm{A}^\top)^{-1}\bm{A}\bm{J}\,,
  \label{eq:fisher}
\end{equation}
whose inverse bounds the covariance of any unbiased estimator of $\bm{\theta}$
from $\bm{y}$ (Cram\'er-Rao lower bound). 

\mypar{MMSE estimator for images}
When the goal is to reconstruct image $\bm{x}$ from $\bm{y}$, we assess the
quality of an estimator via the minimum mean
squared error (MMSE). Here, we assume both $\overline{\bm{x}}$ and
$\bm{\theta}$ are known, which models a scene whose parameters vary little
compared with its other variability.
Estimating $\bm{x}$ then amounts to estimating $\bm{n}$ from
$\widetilde{\bm{y}} := \bm{y} - \bm{A}(\overline{\bm{x}} + \bm{J}\bm{\theta}) =
\bm{A}\bm{n} + \bm{\eta}$. 
As $\bm{n}$ and $\widetilde{\bm{y}}$ are jointly
Gaussian with zero mean, covariance matrices $\bm{C}$ and
$\bm{C}_{\widetilde{\bm{y}}} = \bm{A}\bm{B}\bm{A}^\top$, and cross-covariance
$\bm{C}_{\bm{n}\widetilde{\bm{y}}} = \mathbb{E}[\bm{n}\widetilde{\bm{y}}^\top]
= \bm{C}\bm{A}^\top$, the MMSE estimator of $\bm{n}$ is the conditional
mean~\cite[Ch.~10]{Kay93-FundamentalsOfStatisticalSignalProcessing-EstimationTheory}
\begin{align}
  \label{eq:mmse_n}
  \widehat{\bm{n}}
  &:= \mathbb{E}[\bm{n} \,|\, \widetilde{\bm{y}}]
  = \mathbb{E}[\bm{n}]
  + \bm{C}_{\bm{n}\widetilde{\bm{y}}}\bm{C}_{\widetilde{\bm{y}}}^{-1}
    \big(\widetilde{\bm{y}} - \mathbb{E}[\widetilde{\bm{y}}]\big)
  = \bm{T}\widetilde{\bm{y}},
\end{align}
with $\bm{T} := \bm{C}\bm{A}^\top(\bm{A}\bm{B}\bm{A}^\top)^{-1}$. Its error
$\bm{e} := \bm{n} - \widehat{\bm{n}}$ is uncorrelated with the data: 
$\mathbb{E}[\bm{e}\widetilde{\bm{y}}^\top] = \bm{C}_{\bm{n}\widetilde{\bm{y}}} -
\bm{T}\bm{C}_{\widetilde{\bm{y}}} = \bm{0}$. Hence, the MSE associated to the
MMSE estimator is
\begin{align}
  \text{MSE}(\bm{A}) 
  :&= 
  \mathbb{E}[\bm{e}^\top \bm{e}] 
  = 
  \mathbb{E}[\tr(\bm{e}^\top \bm{e})]
  = 
  \tr(\mathbb{E}[\bm{e}\bm{e}^\top])
  \notag
  \\
  &=
  \tr(\mathbb{E}[\bm{e}\bm{n}^\top])
  -
  \tr(\mathbb{E}[\bm{e}\widetilde{\bm{y}}^\top]\bm{T}^\top)
  \notag
  \\
  &
  = \tr(\bm{C}) - \tr(\bm{T}\bm{A}\bm{C})
  \notag
  \\
  &= 
  \tr(\bm{C}) -
  \tr(\bm{C}\bm{A}^\top(\bm{A}\bm{B}\bm{A}^\top)^{-1}\bm{A}\bm{C})\,.
  \label{eq:mse}
\end{align}
We used $\bm{e} = \bm{n} - \widehat{\bm{n}}$, \eqref{eq:mmse_n},
$\mathbb{E}[\bm{e}\widetilde{\bm{y}}^\top] = \bm{0}$,
$\mathbb{E}[\bm{n}\bm{n}^\top] = \bm{C}$, and
$\mathbb{E}[\widetilde{\bm{y}}\bm{n}^\top] = \bm{A}\bm{C}$, and
expanded $\bm{T}$ in~\eqref{eq:mse}.

\mypar{Problem formulation}
Our goal is to compare two designs of $\bm{A}$ under the same light
budget: the best design for the image,
\begin{equation*}
  \begin{array}[t]{cl}
    \underset{\bm{A} \in \R^{K \times N}}{\text{minimize}} & \mathrm{MSE}(\bm{A}) \\
    \text{subject to} & \bm{A}\bm{A}^\top = \bm{I}_K\,,
  \end{array}
  \tag{P$_{\mathrm{img}}$}
  \label{eq:Pimg}
\end{equation*}
and the best design for $\bm{\theta}$,
\begin{equation*}
  \begin{array}[t]{cl}
    \underset{\bm{A} \in \R^{K \times N}}{\text{maximize}} & \rho(\bm{I}_{\bm{A}}) \\
    \text{subject to} & \bm{A}\bm{A}^\top = \bm{I}_K\,,
  \end{array}
  \tag{P$_{\theta}$}
  \label{eq:Ptheta}
\end{equation*}
where $\rho$ is any criterion that increases with the Loewner order, e.g.,
$\rho = \log\det$ (D-optimal design) or $\rho(\bm{I}) = -\tr(\bm{I}^{-1})$
(A-optimal
design)~\cite{Goodwin77-DynamicSystemIdentification,Ucinski05-OptimalMeasurementMethodsForDistributedParameterSystemIdentification}.
Problem~\eqref{eq:Ptheta} is akin to optimal experiment design and sensor
placement~\cite{Manohar18-DataDrivenSparseSensorPlacementForReconstruction}.
Indeed, sensor placement chooses the pixels to reconstruct a field by solving a
version of~\eqref{eq:Pimg}. In contrast, we compare the solutions
of~\eqref{eq:Pimg} and~\eqref{eq:Ptheta} for the same scene, and analyze how
much of the information $\bm{I}^\star$ on $\bm{\theta}$ the image-optimal
design retains.

\subsection{Separation Result}

Before analyzing~\eqref{eq:Pimg} and~\eqref{eq:Ptheta}, we express their
objectives in terms of the orthogonal projection $\bm{P}_{\bm{A}}$ onto
$\mathrm{range}(\bm{B}^{1/2}\bm{A}^\top)$, a subspace of dimension $K$. Because
$\bm{B} \succ \bm{0}$ and $\bm{A}^\top$ has orthonormal columns,
$\bm{B}^{1/2}\bm{A}^\top$ has full column rank, so $\bm{P}_{\bm{A}} =
\bm{B}^{1/2}\bm{A}^\top(\bm{A}\bm{B}\bm{A}^\top)^{-1}\bm{A}\bm{B}^{1/2}$.

\begin{Lemma}[Projection identity]
\label{lem:projection}
Define $\bm{W} := \bm{B}^{-1/2}\bm{J}$ as the whitened sensitivity and
$\bm{\Gamma} := \bm{B}^{-1/2}\bm{C}^2\bm{B}^{-1/2}$. Then,
\begin{equation}
  \bm{I}_{\bm{A}} = \bm{W}^\top\bm{P}_{\bm{A}}\bm{W},
  \qquad
  \mathrm{MSE}(\bm{A}) = \tr(\bm{C}) - \tr(\bm{P}_{\bm{A}}\bm{\Gamma}).
  \label{eq:identity}
\end{equation}
\end{Lemma}

\begin{proof}
Substituting $\bm{J} = \bm{B}^{1/2}\bm{W}$ in~\eqref{eq:fisher} gives the
first identity. In the second term of~\eqref{eq:mse}, writing the first
$\bm{C}$ as $(\bm{C}\bm{B}^{-1/2})\bm{B}^{1/2}$ and the last one as
$\bm{B}^{1/2}(\bm{B}^{-1/2}\bm{C})$, and using the cyclic property of the
trace, gives the second.
\end{proof}

In words, both objectives depend on the design only through the subspace
$\range(\bm{A}^\top)$. Yet, they score that subspace
differently. 
Notice that the eigenvalues of $\bm{\Gamma}$ are $\lambda_i^2/(\lambda_i +
\sigma^2)$ which, since they increase with
$\lambda_i$, have the same ordering as the eigenvalues of $\bm{C}$.
Image quality rewards subspaces where the scene varies the most,
i.e., the top eigenvectors of $\bm{\Gamma}$ (and $\bm{C}$). Information on
$\bm{\theta}$, in contrast, rewards subspaces containing the whitened
sensitivity $\bm{W}$.
We now present our separation result. Recall the definitions of Fisher information
in~\eqref{eq:fisher_full}-\eqref{eq:fisher}.

\begin{Proposition}[Images versus parameters]
\label{prop:separation}
Let the scene $\bm{x}$ and the measurements $\bm{y}$ be as
in~\eqref{eq:scene}-\eqref{eq:meas}. Then,
\begin{enumerate}[leftmargin=1.5em]
\item[(a)] \textit{Parameter-optimal measurements.} Every $\bm{A}$ with
$\bm{A}\bm{A}^\top = \bm{I}_K$ satisfies $\bm{I}_{\bm{A}} \preceq \bm{I}^\star$,
with equality if and only if
$\range(\bm{B}^{-1}\bm{J}) \subseteq \range(\bm{A}^\top)$. Hence, any $\bm{A}$
with $K = p$
orthonormal rows that span $\range(\bm{B}^{-1}\bm{J})$
solves~\eqref{eq:Ptheta} for every criterion $\rho$, independently of $N$.
\item[(b)] \textit{Image-optimal measurements.} The design
$\bm{A}_{\mathrm{img}} = [\bm{u}_1, \dots, \bm{u}_K]^\top$
solves~\eqref{eq:Pimg} and achieves
\begin{equation}
  \bm{I}_{\mathrm{img}} = \sum_{k=1}^{K} \frac{\bm{J}^\top\bm{u}_k\bm{u}_k^\top\bm{J}}{\lambda_k + \sigma^2}.
  \label{eq:Iimg}
\end{equation}
\item[(c)] \textit{Local traces.} Consider a stationary scene, i.e., $\bm{C}$
  is circulant, so that its eigenvectors can be taken as real Fourier modes.
  Assume that $\bm{A} = \bm{A}_{\mathrm{img}}$ keeps the constant mode and $m$
  complete pairs of cosine and sine modes, with
  $K = 2m + 1 < N$,  and that the parameter leaves a local trace: $\bm{J} =
  \bm{e}_i$, a canonical vector, for some pixel $i$. Then,
\begin{equation}
  \frac{\bm{I}_{\mathrm{img}}}{\bm{I}^\star}
  = \frac{\sum_{k=1}^{K} (\lambda_k + \sigma^2)^{-1}}{\sum_{k=1}^{N} (\lambda_k + \sigma^2)^{-1}}
  \le \frac{K}{N},
  \label{eq:ratio}
\end{equation}
with equality if and only if $\lambda_1 = \cdots = \lambda_N$ (white scene).
\end{enumerate}
\end{Proposition}

\begin{proof}
(a) This is linear
sufficiency~\cite{Baksalary81-LinearTransformationsPreservingBestLinearUnbiasedEstimators};
we give a short proof. By Lemma~\ref{lem:projection}, $\bm{I}_{\bm{A}} =
\bm{W}^\top\bm{P}_{\bm{A}}\bm{W}$, and $\bm{I}^\star =
\bm{J}^\top\bm{B}^{-1}\bm{J} = \bm{W}^\top\bm{W}$. As $\bm{I}_N -
\bm{P}_{\bm{A}}$ is an orthogonal projector (symmetric and idempotent), $\bm{I}^\star - \bm{I}_{\bm{A}} 
  = 
  \bm{W}^\top(\bm{I}_N - \bm{P}_{\bm{A}})\bm{W}
  = 
  \big((\bm{I}_N - \bm{P}_{\bm{A}})\bm{W}\big)^\top\big((\bm{I}_N - \bm{P}_{\bm{A}})\bm{W}\big)
\succeq \bm{0}$, with equality if and only if $(\bm{I}_N - \bm{P}_{\bm{A}})\bm{W} = \bm{0}$,
i.e., $\range(\bm{W}) \subseteq \range(\bm{B}^{1/2}\bm{A}^\top)$. Multiplying both
subspaces by $\bm{B}^{-1/2}$ gives the stated condition. As
$\range(\bm{B}^{-1}\bm{J})$ has dimension at most $p$, any $p$ orthonormal rows
spanning it achieve $\bm{I}^\star$, the largest information in the Loewner
order, and thus maximize any criterion $\rho$ that increases with it.

(b) It is well-known that principal components minimize reconstruction error;
we give a short proof in our setup. By~\eqref{eq:identity}, minimizing
$\mathrm{MSE}(\bm{A})$ amounts to
maximizing $\tr(\bm{P}_{\bm{A}}\bm{\Gamma})$. As $\bm{B}$ and $\bm{C}$ share
eigenvectors, $\bm{\Gamma} = \sum_{k=1}^{N}\gamma_k\bm{u}_k\bm{u}_k^\top$ with
$\gamma_k := \lambda_k^2/(\lambda_k + \sigma^2)$ and, as noted after
Lemma~\ref{lem:projection}, $\gamma_1 \ge \cdots \ge \gamma_N \ge 0$.
As $\bm{\Gamma} \succeq \bm{0}$,
these are also its singular values. The singular values of the rank-$K$
orthogonal projector $\bm{P}_{\bm{A}}$ are $K$ ones and $N - K$ zeros. Hence, by
von Neumann's trace theorem~\cite[Thm.~7.4.1.1]{Horn13-MatrixAnalysis},
\begin{equation*}
  \tr(\bm{P}_{\bm{A}}\bm{\Gamma})
  \le \sum_{k=1}^{N}\sigma_k(\bm{P}_{\bm{A}})\,\sigma_k(\bm{\Gamma})
  = \sum_{k \le K}\gamma_k.
\end{equation*}
Let  $\bm{U}_K := [\bm{u}_1, \dots, \bm{u}_K]$ and 
$\bm{D} := \Diag(\lambda_1 + \sigma^2, \dots, \lambda_K + \sigma^2)$.
For $\bm{A} = \bm{A}_{\mathrm{img}} = \bm{U}_K^\top$, we have
$\bm{B}^{1/2}\bm{A}^\top = \bm{U}_K\bm{D}^{1/2}$ and
$\bm{A}\bm{B}\bm{A}^\top = \bm{D}$.
Hence, $\bm{P}_{\bm{A}} = \bm{U}_K\bm{D}^{1/2}\bm{D}^{-1}\bm{D}^{1/2}\bm{U}_K^\top
= \sum_{k \le K}\bm{u}_k\bm{u}_k^\top$ and, as
$\bm{\Gamma}\bm{u}_k = \gamma_k\bm{u}_k$,
$\tr(\bm{P}_{\bm{A}}\bm{\Gamma}) = \sum_{k \le K}\bm{u}_k^\top\bm{\Gamma}\bm{u}_k
= \sum_{k \le K}\gamma_k$, attaining the bound. Finally, substituting
$\bm{A}\bm{B}\bm{A}^\top = \bm{D}$ in~\eqref{eq:fisher} gives~\eqref{eq:Iimg}.

(c) 
Here $p = 1$, so
$\bm{I}_{\mathrm{img}}$ and $\bm{I}^\star$ are scalars.
Let $\bm{F} \in \mathbb{C}^{N \times N}$ be the unitary DFT matrix,
with entries
$F_{fn} = e^{-\mathrm{j}2\pi f n/N}/\sqrt{N}$ for $f, n = 0, \dots, N - 1$, and
let $\bm{\phi}_f$ be the $f$th column of $\bm{F}^*$, whose $n$th entry is
$e^{\mathrm{j}2\pi f n/N}/\sqrt{N}$. Any matrix
$\bm{M} = \bm{F}^*\bm{\Delta}\bm{F} = \sum_{f} \Delta_{ff}\bm{\phi}_f\bm{\phi}_f^*$,
with $\bm{\Delta}$ diagonal, satisfies at every pixel $i$
\begin{equation}
  M_{ii} = \sum_{f=0}^{N-1} \Delta_{ff}\,|\bm{e}_i^\top\bm{\phi}_f|^2
  = \frac{1}{N}\tr(\bm{\Delta}),
  \label{eq:diagM}
\end{equation}
as $|\bm{e}_i^\top\bm{\phi}_f|^2 = 1/N$.
As $\bm{C}$ is circulant, so are $\bm{B}$ and $\bm{B}^{-1}$, and $\bm{F}$
diagonalizes all of them. In particular,
$\bm{B}^{-1} = \bm{F}^* \bm{\Delta}\bm{F}$, where $\bm{\Delta}$ is diagonal
and holds the precisions $t_k := (\lambda_k + \sigma^2)^{-1}$,
$k = 1, \dots, N$, ordered by frequency rather than by $k$. Because
$\bm{J} = \bm{e}_i$, \eqref{eq:diagM} gives
\begin{equation}
  I^\star
  =
  \bm{e}_i^\top\bm{B}^{-1}\bm{e}_i
  =
  \frac{1}{N}\sum_{k=1}^{N} t_k\,.
  \label{eq:trace_istar}
\end{equation}
Similarly, substituting $\bm{J} = \bm{e}_i$ in~\eqref{eq:Iimg} gives
$I_{\mathrm{img}} = M_{ii}$ for
$\bm{M} := \sum_{k=1}^{K} t_k\bm{u}_k\bm{u}_k^\top$, where the $\bm{u}_k$ are
real. To write $\bm{M}$ as $\bm{F}^*\bm{\Delta}_K\bm{F}$, note that the
constant mode is $\bm{\phi}_0$ and that the cosine and sine modes of frequency
$f$ are $\bm{c}_f = (\bm{\phi}_f + \bm{\phi}_{N-f})/\sqrt{2}$ and
$\bm{s}_f = (\bm{\phi}_f - \bm{\phi}_{N-f})/(\sqrt{2}\,\mathrm{j})$. Both pairs are
orthonormal bases of the same plane, so
$\bm{c}_f\bm{c}_f^\top + \bm{s}_f\bm{s}_f^\top
= \bm{\phi}_f\bm{\phi}_f^* + \bm{\phi}_{N-f}\bm{\phi}_{N-f}^*$, the orthogonal
projector onto that plane. As $\bm{c}_f$ and $\bm{s}_f$ share an eigenvalue and
$\bm{A}_{\mathrm{img}}$ keeps complete pairs, they enter $\bm{M}$ with the same
weight. Hence, $\bm{M} = \bm{F}^*\bm{\Delta}_K\bm{F}$, where $\bm{\Delta}_K$
keeps the $K$ entries of $\bm{\Delta}$ of the kept modes and sets the others to
zero. Thus, using \eqref{eq:diagM},
\begin{equation}
  I_{\mathrm{img}}
  =
  \frac{1}{N}\sum_{k=1}^{K} t_k\,.
  \label{eq:trace_img}
\end{equation}
Dividing~\eqref{eq:trace_img} by~\eqref{eq:trace_istar}, we
obtain the equality in~\eqref{eq:ratio}.
To prove the bound and see when equality holds, notice that because
$\lambda_1 \ge \cdots \ge \lambda_N$, we have
$t_1 \le \cdots \le t_N$, i.e., the numerator keeps the $K$ smallest terms of the
denominator. Each of them is at most $t_K$, and each of the other $N - K$ terms
is at least $t_{K+1} \ge t_K$. So, the means
$\overline{t}_1 := \frac{1}{K}\sum_{k \le K} t_k$ and
$\overline{t}_2 := \frac{1}{N - K}\sum_{k > K} t_k$, which exist because $K < N$,
satisfy
\begin{equation*}
  \overline{t}_1 \le t_K \le t_{K+1} \le \overline{t}_2.
\end{equation*}
The mean of all $N$ terms,
$\frac{1}{N}\sum_{k=1}^{N} t_k = \frac{K}{N}\overline{t}_1 + \frac{N - K}{N}\overline{t}_2$,
is therefore at least $\overline{t}_1$, which rearranges to
$\sum_{k \le K} t_k / \sum_{k=1}^{N} t_k \le K/N$. Equality holds if and only if
$\overline{t}_1 = \overline{t}_2$, i.e., if and only if every inequality in the
chain is tight. This means $t_1 = \cdots = t_K = t_{K+1} = \cdots = t_N$ or,
equivalently, $\lambda_1 = \cdots = \lambda_N$.
\end{proof}

\begin{remark}[Variance versus precision]
Let $\mathcal{I}_k := (\lambda_k + \sigma^2)^{-1}/N$ be the information
associated to mode $k$.
Prop.~\ref{prop:separation}(c)
shows that $I^\star = \sum_{k=1}^{N} \mathcal{I}_k$ and
$I_{\mathrm{img}} = \sum_{k=1}^{K} \mathcal{I}_k$,
as an image-optimal design selects the $K$ modes with the largest variance
$\lambda_k$. Because precision is the
inverse of variance, these are the $K$ modes that contain the least information
on the parameter, hence at most a fraction $K/N$ of it.
In contrast, $p$ parameter-optimal
measurements always retain all of the information.
\end{remark}

\begin{remark}[2D images]
\label{rem:2d}
Prop.~\ref{prop:separation}(c) also holds for a vectorized image, if $\bm{C}$
is block circulant with circulant blocks and $\bm{A}_{\mathrm{img}}$ keeps the
constant mode and complete pairs of modes. The proof is the same with the
two-dimensional DFT, whose entries also have squared modulus $1/N$ and whose
modes pair up in the same way.
\end{remark}

\begin{remark}[Parameters that vary across scenes]
\label{rem:prior}
If $\bm{\theta}$ varies across scenes, e.g., $\bm{\theta} \sim
\mathcal{N}(\bm{0}, s^2\bm{I}_p)$, %
the image-optimal design follows the covariance $\bm{C} +
s^2\bm{J}\bm{J}^\top$,
not $\bm{C}$. The separation then holds if the parameter varies
less than the modes that the image keeps: for a local trace, roughly if
$s^2 < \lambda_K$. In Fig.~\ref{fig:separation} below, where
$\lambda_{17} = 0.25$, $17$ image-optimal measurements retain $4.0\%$,
$6.4\%$, $59\%$, and $99\%$ of the information on $\theta$ for $s^2 = 0$,
$0.1$, $0.3$, and $1$. That is, image-optimal measurements discard a
parameter when the parameter varies less than the scene variability that the image
keeps. This occurs for subtle physical effects with a local trace, e.g.,
a small change in the height of a liquid surface in an image with a textured background.
\end{remark}

\subsection{Numerical Illustration}

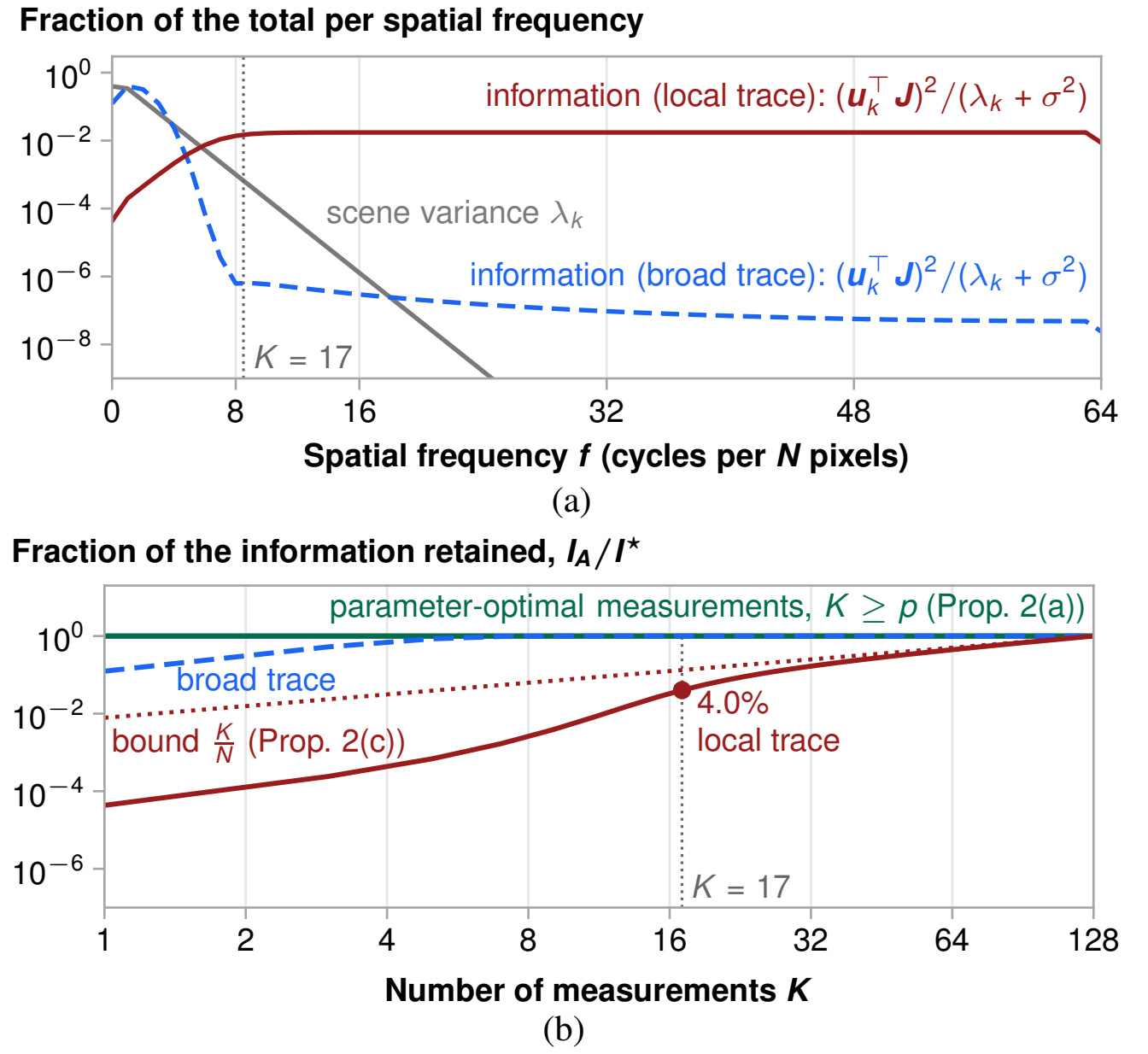
\begin{figure}[t]
  \centering
  \begin{pspicture}(8.6,3.9)
    \rput[lb](0,0.66){\includegraphics{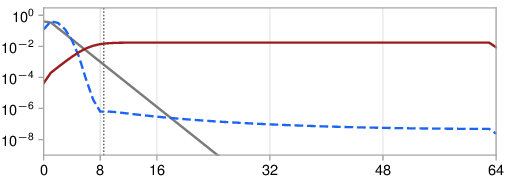}}
    \rput[lt](0.02,3.9){\figaxis{Fraction of the total per spatial frequency}}
    \rput[b](4.57,0.3){\figaxis{Spatial frequency $f$ (cycles per $N$ pixels)}}
    \rput[b](4.3,-0.05){\footnotesize (a)}
    \rput[l](2.4,2.3){\figtext{figgrey}{scene variance $\lambda_k$}}
    \rput[rb](8.3,3.07){\figtext{figred}{information (local trace):
      $(\textbf{\textit{u}}_k^\top\textbf{\textit{J}})^2/(\lambda_k + \sigma^2)$}}
    \rput[rb](8.3,1.68){\figtext{figblue}{information (broad trace):
      $(\textbf{\textit{u}}_k^\top\textbf{\textit{J}})^2/(\lambda_k + \sigma^2)$}}
    \rput[lb](1.83,1.11){\figtext{black!60}{$K = 17$}}
  \end{pspicture}

  \vspace{0.2cm}
  \begin{pspicture}(8.6,3.9)
    \rput[lb](0,0.66){\includegraphics{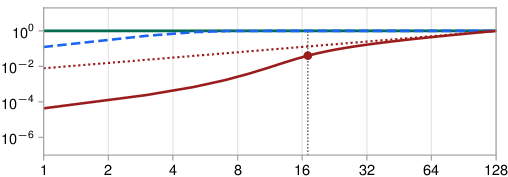}}
    \rput[lt](0.02,3.9){\figaxis{Fraction of the information retained, $I_{\bm{A}}/I^\star$}}
    \rput[b](4.57,0.3){\figaxis{Number of measurements $K$}}
    \rput[b](4.3,-0.05){\footnotesize (b)}
    \rput[rb](8.35,3.23){\figtext{figgreen}{parameter-optimal measurements, $K \ge p$ (Prop.~\ref*{prop:separation}(a))}}
    \rput[l](1.3,2.8){\figtext{figblue}{broad trace}}
    \rput[lt](0.8,2.46){\figtext{figred}{bound $\frac{K}{N}$ (Prop.~\ref*{prop:separation}(c))}}
    \rput[lt](5.33,2.42){\figtext{figred}{local trace}}
    \rput[l](5.33,2.62){\figtext{figred}{$4.0\%$}}
    \rput[lb](5.28,1.11){\figtext{black!60}{$K = 17$}}
  \end{pspicture}
  \vspace{-0.2cm}
  \caption{Prop.~\ref{prop:separation} for $N = 128$ pixels.
    (a) Fraction of the scene variance and of the information on $\theta$ per
    spatial frequency; displayed values are normalized (each curve sums
    to $1$ over $f$). Image-optimal measurements keep the frequencies with the most
    variance ($K \leq 17$). (b) Fraction of the information
    on $\theta$ retained by $K$ measurements. Parameter-optimal measurements always
    retain all of it. Image-optimal measurements retain all of it for a broad
  trace, but not for a local trace, below the $K/N$ bound of
Prop.~\ref{prop:separation}(c).}
  \label{fig:separation}
\end{figure}

Fig.~\ref{fig:separation} illustrates and validates Prop.~\ref{prop:separation} on a
one-dimensional scene of $N = 128$ pixels, e.g., one row or column of an image.

\mypar{Scene variability}
We assume stationary variability $\bm{n}$ in~\eqref{eq:scene}, with circulant
$\bm{C}$. Its eigenvectors $\bm{u}_k$ are the real Fourier modes: the constant
mode (spatial frequency $f = 0$), a cosine and a sine for each $f = 1, \dots,
63$, and the alternating mode ($f = 64$); $f$ is measured in cycles per $N$ pixels.
We make each mode vary smoothly with frequency: $\lambda(f) = 200\,e^{-f/1.2}$.
For example, from $f=0$ to $f=1$ to $f=8$, the variance of a
mode drops from $200$ to $87$ to $0.25$. For $f \geq 7$, it is below the read
noise level in~\eqref{eq:meas}, which we set to $\sigma=1$.
As $\tr(\bm{C})\simeq 507$, each pixel has variance $\tr(\bm{C})/N \simeq 4$. Ordered by variance, the
modes are the constant mode, then the pairs of $f = 1$, $f = 2$, and so on;
e.g., $\lambda_{16} = \lambda_{17} = \lambda(8) = 0.25$. As the baseline
$\overline{\bm{x}}$ does not affect the information, we omit it.

\mypar{Parameters}
We consider two separate problems, each with a scalar parameter $\theta$
($p = 1$) and a trace centered at pixel $i = 42$: a local trace
$\bm{J} = \bm{e}_i$, which changes only pixel $i$, and a broad trace,
$J_n = e^{-(n - i)^2/(2\cdot 12^2)}$, a Gaussian bump with a standard deviation
of $12$ pixels. The local trace is, e.g., that of the height of a liquid in one column of an
image of a vial: if the surface is sharp, a small change in its height changes only the pixel
that it crosses [see~\eqref{eq:mu_pixel}]. At a given instant, a parameter of the liquid
affects the column only via this height, so its trace is proportional to $\bm{e}_i$ too, and
the fraction of information retained is the same. In both problems, $\bm{J}$ and $\theta$ are fixed across scenes, i.e.,
$s^2 = 0$ in Remark~\ref{rem:prior}. So, the image-optimal design follows
just $\bm{C}$ and is the same for both traces.

\mypar{Designs}
We take $K$ odd, $K = 1, 3, \dots, 127$, so that the image-optimal design
$\bm{A}_{\mathrm{img}}$ keeps complete pairs, as Prop.~\ref{prop:separation}(c)
requires: its $K$ modes with largest variance are the constant mode and the pairs
up to $f = (K - 1)/2$. From Prop.~\ref{prop:separation}(a),
$(\bm{B}^{-1}\bm{J})^\top/\|\bm{B}^{-1}\bm{J}\|_2$
is a parameter-optimal measurement; for $K > 1$, we complete it with $K - 1$
random orthonormal rows; any such completion
retains all the information.
For each trace, we compute
$I^\star$ from~\eqref{eq:fisher_full}, $I_{\bm{A}}$ from~\eqref{eq:fisher}, and
report $I_{\bm{A}}/I^\star$, which equals~\eqref{eq:ratio} for the local trace only.

\mypar{Results} 
Fig.~\ref{fig:separation}(a) displays, as a function of the spatial
frequency $f$, the scene variance and, for both traces, the information in all
$N$ noisy pixels, $I^\star = \sum_k (\bm{u}_k^\top\bm{J})^2/(\lambda_k + \sigma^2)$.
Each value adds the terms of the modes of frequency $f$ (two, except at $f=0$
and $f=64$) and is normalized by the total. For example, the scene variance at
$f$ is $2\lambda(f)/\tr(\bm{C})$ for $1 \le f \le 63$, and
$\lambda(f)/\tr(\bm{C})$ for $f\in \{0,64\}$; the information is normalized by
$I^\star$. The scene variance,
which the image-optimal design follows, concentrates at low frequencies, and the
information on the broad trace does too. However, information on the local trace
spreads over all frequencies: each mode retains information proportional to
its precision $(\lambda_k + \sigma^2)^{-1}$, which increases until around
$f=10$, after which it levels off, as $\sigma^2$ dominates. As a result, in
Fig.~\ref{fig:separation}(b), $K = 17$ image-optimal measurements, i.e.,
frequencies up to $f = 8$, retain essentially all the information on the broad
parameter ($>\!99.9\%$), but only $4.0\%$ of that on the local one, as given
exactly by~\eqref{eq:ratio}, and below the bound $K/N = 13.3\%$. A single
parameter-optimal measurement retains all of it, for either trace.

\section{Measurements under a Photon Budget}
\label{sec:budget}

The model~\eqref{eq:meas} in Section~\ref{sec:separation} assumes
$\bm{A}\bm{A}^\top = \bm{I}_K$, giving each measurement the same noise level
and weight, independently of $K$. It also allows measurements with negative
coefficients. A camera with a micromirror array, however, works differently:
each photon reaches at most one read-out, every counted photon has the same
weight, and the noise of a read-out increases with the amount of light it
collects. This changes the answer to the second question of
Section~\ref{sec:intro}.

\begin{figure}[t]
  \centering
  \begin{pspicture}(8.6,2.4)
    \psset{linewidth=0.3pt,arrowinset=0,arrowsize=2pt}
    \def\figsum#1#2#3{\rput(#2,#3){\textcolor{#1}{\scriptsize$\Sigma$}}}%
    \def\figband#1#2#3#4#5{%
      \psline[linecolor=#1](12.3,#2)(12.7,#2)(12.7,#3)(12.3,#3)%
      \psline[linecolor=#1]{->}(12.7,#4)(13.5,#4)\figsum{#1}{14}{#4}%
      \psline[linecolor=#1]{->}(14.5,#4)(15.5,#4)\rput[l](15.7,#4){\figtext{#1}{$y_#5$}}}
    \rput(0.45,0.7){\psset{unit=0.2cm}%
      \foreach \c in {1,2,5}{\psframe*[linecolor=figgreen](\c,0)(\numexpr\c+1\relax,6)}%
      \foreach \c in {6,9,10}{\psframe*[linecolor=figblue](\c,0)(\numexpr\c+1\relax,6)}%
      \multido{\i=0+1}{13}{\psline[linecolor=black!25](\i,0)(\i,6)}%
      \multido{\i=0+1}{7}{\psline[linecolor=black!25](0,\i)(12,\i)}%
      \psline[linestyle=dashed,dash=2pt 1.5pt,linewidth=0.6pt,linecolor=black!70](6,-0.2)(6,6.4)%
      \psframe[linewidth=0.9pt,linecolor=black](3,4)(4,5)%
      \psline[linewidth=0.4pt,linecolor=black](3.5,5)(3.5,6.9)%
      \rput[lb](2.3,6.9){\figtext{black}{cell $n$: $x_n \sim \mathrm{Poisson}\big(\mu_n(\bm{\theta})\big)$}}%
      \rput{90}(-0.9,3){\figtext{black!70}{pixels}}%
      \psline[linecolor=black!70,linewidth=0.5pt]{->}(0,-0.6)(12.6,-0.6)%
      \rput[l](12.9,-0.6){\figtext{black!70}{time}}%
      \psframe*[linecolor=black!65](12.7,4)(13.5,4.8)\rput[l](13.8,4.4){\figtext{black!70}{$v_{kn}\!=\!1$}}%
      \psframe[linecolor=black!65](12.7,2)(13.5,2.8)\rput[l](13.8,2.4){\figtext{black!70}{$v_{kn}\!=\!0$}}%
      \psset{linewidth=0.5pt}%
      \psline[linecolor=figgreen](0.2,-1.2)(0.2,-1.6)(5.8,-1.6)(5.8,-1.2)%
      \psline[linecolor=figgreen]{->}(3,-1.6)(3,-2.3)\figsum{figgreen}{3}{-2.8}%
      \psline[linecolor=figgreen]{->}(3.5,-2.8)(4.6,-2.8)\rput[l](4.8,-2.8){\figtext{figgreen}{$y_1$}}%
      \psline[linecolor=figblue](6.2,-1.2)(6.2,-1.6)(11.8,-1.6)(11.8,-1.2)%
      \psline[linecolor=figblue]{->}(9,-1.6)(9,-2.3)\figsum{figblue}{9}{-2.8}%
      \psline[linecolor=figblue]{->}(9.5,-2.8)(10.6,-2.8)\rput[l](10.8,-2.8){\figtext{figblue}{$y_2$}}%
    }
    \rput(5.15,0.7){\psset{unit=0.2cm}%
      \foreach \c/\w in {0/15,1/45,2/85,3/100,4/80,5/40,6/10,7/35,8/80,9/100,10/75,11/30}%
        {\psframe*[linecolor=figgreen!\w!white](\c,4)(\numexpr\c+1\relax,6)}%
      \foreach \c/\w in {0/100,1/75,2/35,3/10,4/30,5/70,6/100,7/70,8/30,9/10,10/35,11/80}%
        {\psframe*[linecolor=figblue!\w!white](\c,2)(\numexpr\c+1\relax,4)}%
      \foreach \c/\w in {0/10,1/20,2/35,3/50,4/65,5/80,6/95,7/80,8/60,9/40,10/25,11/10}%
        {\psframe*[linecolor=figorange!\w!white](\c,0)(\numexpr\c+1\relax,2)}%
      \multido{\i=0+1}{13}{\psline[linecolor=black!25](\i,0)(\i,6)}%
      \multido{\i=0+1}{7}{\psline[linecolor=black!25](0,\i)(12,\i)}%
      \psline[linewidth=0.6pt](0,2)(12,2)\psline[linewidth=0.6pt](0,4)(12,4)%
      \rput[r](-0.3,5){\figtext{black!70}{$\pi_1$}}%
      \rput[r](-0.3,3){\figtext{black!70}{$\pi_2$}}%
      \rput[r](-0.3,1){\figtext{black!70}{$\pi_3$}}%
      \rput{90}(-3.75,3){\figtext{black!70}{fraction}}%
      \rput{90}(-2.4,3){\figtext{black!70}{of pixels}}%
      \psline[linecolor=black!70,linewidth=0.5pt]{->}(0,-0.6)(12.6,-0.6)%
      \rput[l](12.9,-0.6){\figtext{black!70}{time}}%
      \rput[t](6,-1.4){\figtext{black!70}{one exposure; shade: $w_k(t_n)$}}%
      \psset{linewidth=0.5pt}%
      \figband{figgreen}{4.2}{5.8}{5}{1}%
      \figband{figblue}{2.2}{3.8}{3}{2}%
      \figband{figorange}{0.2}{1.8}{1}{3}%
    }
  \end{pspicture}
  \vspace{-0.15cm}
  \caption{Cells and read-outs on a patch of pixels
    (rows) over time bins (columns). Cell $n$ receives $x_n$ photons and sends a
    fraction $v_{kn}$ of them to read-out $y_k$, which adds up ($\Sigma$) all it
    receives. Left: a design under budget~(A), with one binary code per exposure:
    a cell sends to the read-out of its exposure either all its photons (colored) or
    none (white). Right: a design under budget~(B): read-out $k$
    applies a graded code $w_k(t)$, from $0$ (white) to $1$ (full color), to a
    fraction $\pi_k$ of the pixels. As all pixels see the same light, we merge them
    into one cell per time bin: $v_{kn} = \pi_k w_k(t_n)$.
  }
  \label{fig:cells}
\end{figure}
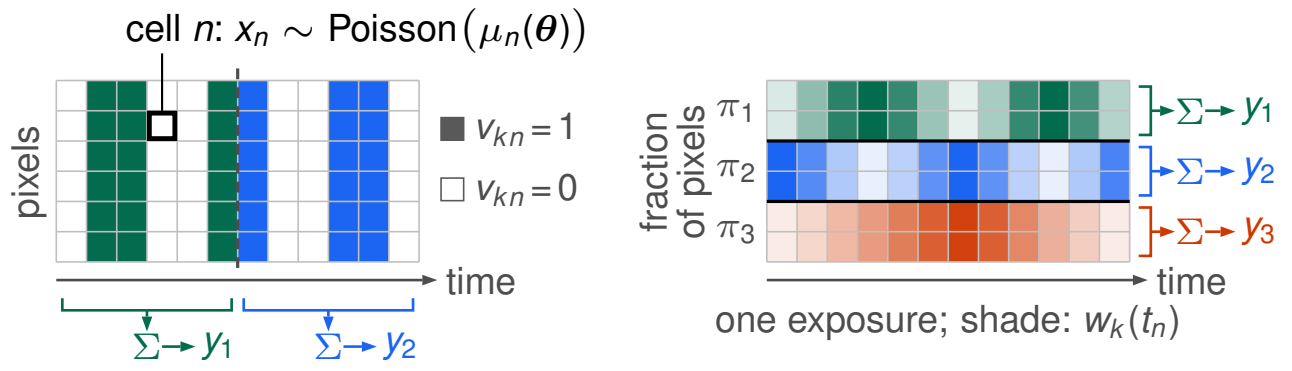

\mypar{Photon counts}
Divide the light that reaches the micromirror array into $N$
cells, e.g., pixels times time bins (Fig.~\ref{fig:cells}), and let $x_n$ be the number of photons in
cell $n$. As photons arrive independently, the counts are independent across
cells~\cite{Snyder91-RandomPointProcessesInTimeAndSpace},
\begin{equation}
  x_n \sim \mathrm{Poisson}\big(\mu_n(\bm{\theta})\big),
  \qquad n = 1, \dots, N,
  \label{eq:photons}
\end{equation}
where $\bm{\mu}(\bm{\theta}) \in \R_{++}^N$ collects the mean photon counts.
Unlike the scene in~\eqref{eq:scene}, the mean $\bm{\mu}(\bm{\theta})$ is not
random: it depends deterministically on the parameters, via the law, the
known excitation, and the optics. For example, when a camera films a shaken
liquid, the photon rate of each pixel follows the motion of the surface, which
depends on the viscosity of the liquid. The
parameters thus enter the mean nonlinearly, through the solution of the law.
Locally, their effect is described by the Jacobian $\bm{J}(\bm{\theta}) :=
\partial\bm{\mu}/\partial\bm{\theta} \in \R^{N \times p}$, which plays the role
of the sensitivity $\bm{J}$ in~\eqref{eq:scene}, but depends on $\bm{\theta}$.
The only randomness in~\eqref{eq:photons} is photon noise. 

\mypar{Read-outs}
A micromirror array routes (i.e., sends) a fraction $v_{kn} \in [0, 1]$ of the photons of
cell $n$ to read-out $k = 1, \dots, K$, which sums them, and discards the rest. No photon is
split: a fraction $v_{kn}$ is realized by pointing the mirrors of cell $n$ at
read-out $k$ for that fraction of its time bin, or of its area. Collecting these
fractions into the design matrix $\bm{V} \in [0, 1]^{K \times N}$, whose $k$th
row $\bm{v}_k^\top$ is the code of read-out $k$, the read-outs are
\begin{equation}
  \bm{y} \sim \mathrm{Poisson}\big(\bm{\nu}\big),
  \qquad \bm{\nu} := \bm{V}\bm{\mu}(\bm{\theta}),
  \label{eq:readouts}
\end{equation}
i.e., $y_k \sim \mathrm{Poisson}(\nu_k)$, independently across $k$. This is the
photon-counting counterpart of~\eqref{eq:meas}, as in compressed sensing under
Poisson
noise~\cite{Raginsky10-CompressedSensingPerformanceBoundsUnderPoissonNoise}:
each row of $\bm{V}$ is a code, as each row of $\bm{A}$ is, but cannot be
negative. The read-outs are Poisson
and, provided no photon reaches two read-outs, also independent. 
We consider two budgets for sharing the light (Fig.~\ref{fig:cells}):
\begin{itemize}
\item[(A)] \textit{Photon routing:} each photon reaches at most one read-out,
  i.e., $\sum_k v_{kn} \le 1$ for every cell $n$, or
  $\bm{V}^\top\bm{1}_K \le \bm{1}_N$.
\item[(B)] \textit{Pixel splitting:} each pixel is assigned to at most one read-out.
  Read-out $k$ has a fraction $\pi_k \in [0, 1]$ of the pixels of a patch, the
  same in every time bin, with $\sum_k \pi_k \le 1$; e.g., $\pi_k = 1/K$ if they
  are split equally. Here, a cell is a time bin of the entire patch, so read-out
  $k$ receives at most a fraction $\pi_k$ of its light: $v_{kn} \le \pi_k$ for
  every $k$ and $n$.
\end{itemize}
Both budgets allow fractional $v_{kn}$, but we will show that binary codes are optimal
(Lemma~\ref{lem:kmeans} and Prop.~\ref{prop:budget}).
Budget (A) is the flux-preserving constraint of Poisson compressed
sensing~\cite{Raginsky10-CompressedSensingPerformanceBoundsUnderPoissonNoise},
and (B), which implies (A), describes one exposure of a camera whose pixel groups
apply different codes and see the same light per pixel, as in assorted-pixel
cameras~\cite{Narasimhan05-EnhancingResolutionAlongMultipleImagingDimensionsUsingAssortedPixels}. %

\mypar{Fisher information}
As the mean of~\eqref{eq:readouts} depends on $\bm{\theta}$ via
$\bm{\nu} = \bm{V}\bm{\mu}(\bm{\theta})$, with derivative $\bm{V}\bm{J}$, the
Fisher information on $\bm{\theta}$ in the read-outs
is~\cite{Kay93-FundamentalsOfStatisticalSignalProcessing-EstimationTheory}
\begin{equation}
  \bm{I}_{\bm{V}}
  = \bm{J}^\top\bm{V}^\top\,\Diag(\bm{V}\bm{\mu})^{-1}\,\bm{V}\bm{J}\,.
  \label{eq:fisher_poisson}
\end{equation}
Read-outs with $\nu_k = 0$ count no photons and contribute zero; we omit them
from~\eqref{eq:fisher_poisson} and from the sums over $k$ below.
Counting cells separately, i.e., $\bm{V} = \bm{I}_N$, gives
$\bm{I}^\star = \bm{J}^\top\Diag(\bm{\mu})^{-1}\bm{J}$.
Compare~\eqref{eq:fisher_poisson} with~\eqref{eq:fisher}: the covariance
$\bm{A}\bm{B}\bm{A}^\top$ of the Gaussian measurements becomes the covariance
$\Diag(\bm{V}\bm{\mu})$ of the Poisson read-outs, which increases with the
light that each read-out collects. To interpret~\eqref{eq:fisher_poisson}, we write it in terms of scores. The
score of cell $n$,
$\bm{s}_n := \partial\log\mu_n/\partial\bm{\theta}
= (\partial\mu_n/\partial\bm{\theta})/\mu_n \in \R^p$, measures how strongly
the photon rate of the cell responds to the parameters; $\bm{s}_n^\top$ is the
$n$th row of $\Diag(\bm{\mu})^{-1}\bm{J}$. Likewise, the score of read-out $k$
is
\begin{equation}
  \overline{\bm{s}}_k
  := \frac{\partial\log\nu_k}{\partial\bm{\theta}}
  = \frac{1}{\nu_k}\sum_n v_{kn}\frac{\partial\mu_n}{\partial\bm{\theta}}
  = \sum_n \frac{v_{kn}\mu_n}{\nu_k}\,\bm{s}_n,
  \label{eq:mean_score}
\end{equation}
where we used $\nu_k = \sum_n v_{kn}\mu_n$ and
$\partial\mu_n/\partial\bm{\theta} = \mu_n\bm{s}_n$. The weights
$v_{kn}\mu_n/\nu_k$ are non-negative and sum to one (over $n$): they are the
fractions of photons counted by read-out $k$ coming from each cell.
Hence, $\overline{\bm{s}}_k$ is the mean score of the photons that read-out $k$
counts. Since $\Diag(\bm{V}\bm{\mu})^{-1}$ is diagonal,
\eqref{eq:fisher_poisson} is a sum over the read-outs:
$\bm{I}_{\bm{V}} = \sum_k \bm{g}_k\bm{g}_k^\top/\nu_k$, where
$\bm{g}_k^\top := \partial\nu_k/\partial\bm{\theta}^\top$ is the $k$th row of
$\bm{V}\bm{J}$. By~\eqref{eq:mean_score}, $\bm{g}_k = \nu_k\overline{\bm{s}}_k$,
yielding
\begin{equation}
  \bm{I}_{\bm{V}} = \sum_{k} \nu_k\,\overline{\bm{s}}_k\overline{\bm{s}}_k^\top,
  \qquad
  \bm{I}^\star = \sum_{n} \mu_n\,\bm{s}_n\bm{s}_n^\top\,.
  \label{eq:fisher_scores}
\end{equation}
The second identity in~\eqref{eq:fisher_scores} follows from the first with
$\bm{V} = \bm{I}_N$: each read-out counts a single cell, so $\nu_n =
\mu_n$ and $\overline{\bm{s}}_n = \bm{s}_n$. Each read-out thus contributes its
photon count times the outer product of its score: it is informative if it
collects many photons whose scores are large and agree. We neglect read noise,
which only lowers $\bm{I}_{\bm{V}}$. The simulations in Section~\ref{sec:sim}
include it.

\mypar{Scalar parameter}
To gain intuition, consider a scalar parameter $\theta$, i.e., $p = 1$. Then, \eqref{eq:fisher_scores} becomes
$I^\star = \sum_n \mu_n s_n^2$ and $I_{\bm{V}} = \sum_k \nu_k\overline{s}_k^2$.
Counted cell by cell, each photon of cell $n$ contributes $s_n^2$ of
information, whereas counted by read-out $k$, it contributes only
$\overline{s}_k^2$ (square of the mean score of all photons that read-out $k$
counts). To see what is lost, consider the photons that reach read-out $k$:
$v_{kn}\mu_n$ from each cell $n$, and $\nu_k$ in total. As $\overline{s}_k$ is
their mean score, the information those photons would contain if counted cell by
cell decomposes as
\begin{equation}
  \underbrace{\sum_n v_{kn}\mu_n s_n^2}_{\text{cell by cell}}
  = \underbrace{\nu_k\overline{s}_k^2}_{\text{read-out } k}
  + \underbrace{\sum_n v_{kn}\mu_n(s_n - \overline{s}_k)^2}_{\text{lost}},
  \label{eq:split_scalar}
\end{equation}
where we developed $s_n^2 = (\overline{s}_k + s_n - \overline{s}_k)^2$ and
used~\eqref{eq:mean_score} to cancel out the cross term.
So a read-out loses the spread of the scores of the photons it merges, and
the photons that reach no read-out lose all of theirs, $\mu_n s_n^2$. For
example, two cells with the same mean count and scores $1$ and $-1$, merged into
one read-out, give $I_{\bm{V}} = 0$: as $\theta$ grows, one brightens as much as
the other dims. Cells with equal scores, in contrast, merge without loss. This is the classical fact that
grouping a sample loses the within-group variance of the
score~\cite{Kulldorff59-AProblemOfMaximumLikelihoodEstimationFromAGroupedSample}.
Summing~\eqref{eq:split_scalar} over $k$ and adding the photons that reach no
read-out writes $I^\star - I_{\bm{V}}$ as the sum of these two losses. The next
result generalizes this to $p \ge 1$.

\begin{Lemma}[Where photons lose information]
\label{lem:loss}
For any $\bm{V}$,
\begin{align}
  \bm{I}^\star - \bm{I}_{\bm{V}}
  &= \sum_{k} \sum_{n} v_{kn}\mu_n (\bm{s}_n - \overline{\bm{s}}_k)(\bm{s}_n - \overline{\bm{s}}_k)^\top
  \notag\\
  &\quad + \sum_n \Big(1 - \sum_k v_{kn}\Big)\mu_n\bm{s}_n\bm{s}_n^\top.
  \label{eq:loss}
\end{align}
Under budget (A), both sums in~\eqref{eq:loss} are positive semidefinite.
\end{Lemma}

\begin{proof}
As for $p = 1$, we expand the outer product and use
$\sum_n v_{kn}\mu_n\bm{s}_n = \nu_k\overline{\bm{s}}_k$, by~\eqref{eq:mean_score},
and $\sum_n v_{kn}\mu_n = \nu_k$. For each read-out $k$, this gives
\begin{equation*}
  \sum_n v_{kn}\mu_n(\bm{s}_n - \overline{\bm{s}}_k)(\bm{s}_n - \overline{\bm{s}}_k)^\top
  = \sum_n v_{kn}\mu_n\bm{s}_n\bm{s}_n^\top
  - \nu_k\overline{\bm{s}}_k\overline{\bm{s}}_k^\top.
\end{equation*}
Summing over $k$, with~\eqref{eq:fisher_scores} for $\bm{I}_{\bm{V}}$, and
adding the second sum in~\eqref{eq:loss}, whose coefficients complete
$\sum_k v_{kn}$ to $1$, gives
$\sum_n \mu_n\bm{s}_n\bm{s}_n^\top - \bm{I}_{\bm{V}} = \bm{I}^\star - \bm{I}_{\bm{V}}$.
Finally, both sums in~\eqref{eq:loss} combine outer products
$\bm{x}\bm{x}^\top \succeq \bm{0}$ with coefficients $v_{kn}\mu_n \ge 0$
and, under budget (A), $1 - \sum_k v_{kn} \ge 0$.
\end{proof}

\mypar{Design as clustering}
Applying $\tr$ in~\eqref{eq:loss},
$\tr(\bm{I}^\star - \bm{I}_{\bm{V}})$ equals
\begin{align*}
  \sum_k\sum_n v_{kn}\mu_n\|\bm{s}_n - \overline{\bm{s}}_k\|_2^2
  + \sum_n\Big(1 - \sum_k v_{kn}\Big)\mu_n\|\bm{s}_n\|_2^2\,.
\end{align*}
That is, each photon costs the squared distance from its score to the mean score of its
read-out, or to $\bm{0}$ if it is discarded. This is the cost of a
$k$-means clustering of the
scores~\cite{Lloyd82-LeastSquaresQuantizationInPCM}, with one cluster per
read-out, centered at its mean score, and one cluster, centered at $\bm{0}$,
for the discarded photons. It is hard to minimize over $\bm{V}$ directly since,
from~\eqref{eq:mean_score}, the mean scores $\overline{\bm{s}}_k$ depend on
$\bm{V}$ via a ratio. As in $k$-means, we thus make the centers free variables
$\bm{\zeta}_k$, making the cost affine in $\bm{V}$.

\begin{Lemma}[Best design as clustering]
\label{lem:kmeans}
Let $\mathcal{A} := \{\bm{V} \ge \bm{0} : \bm{V}^\top\bm{1}_K \le \bm{1}_N\}$
be the designs that satisfy budget (A). Then,
\begin{equation}
  \min_{\bm{V} \in \mathcal{A}} \tr(\bm{I}^\star - \bm{I}_{\bm{V}})
  = \min_{\bm{\zeta}}\ \sum_n \mu_n \min_{j = 0, \dots, K}
     \|\bm{s}_n - \bm{\zeta}_j\|_2^2,
  \label{eq:kmeans}
\end{equation}
where $\bm{\zeta} = (\bm{\zeta}_1, \dots, \bm{\zeta}_K)$, with
$\bm{\zeta}_k \in \R^p$, and $\bm{\zeta}_0 := \bm{0}$. For optimal centers, a
binary design attains~\eqref{eq:kmeans}: it sends all the photons of cell $n$
to the read-out of its nearest center, and discards the cell if that center is
$\bm{\zeta}_0$. Each read-out that counts photons has center
$\bm{\zeta}_k = \overline{\bm{s}}_k$.
\end{Lemma}

\begin{proof}
Since $\mu_n > 0$, a read-out with $\nu_k = 0$ has $v_{kn} = 0$ for every $n$
and contributes nothing below. For $\bm{V} \in \mathcal{A}$, let
\begin{align*}
  D(\bm{V}, \bm{\zeta})
  &:= \sum_k\sum_n v_{kn}\mu_n\|\bm{s}_n - \bm{\zeta}_k\|_2^2
  \\
  &\quad + \sum_n\Big(1 - \sum_k v_{kn}\Big)\mu_n\|\bm{s}_n\|_2^2.
\end{align*}
Applying~\eqref{eq:split_scalar} to each coordinate of
$\bm{s}_n - \bm{\zeta}_k$
and using the trace of~\eqref{eq:loss}, we
get $D(\bm{V}, \bm{\zeta}) = \tr(\bm{I}^\star - \bm{I}_{\bm{V}}) + \sum_k
\nu_k\|\overline{\bm{s}}_k - \bm{\zeta}_k\|_2^2$. So
$\tr(\bm{I}^\star - \bm{I}_{\bm{V}}) = \min_{\bm{\zeta}} D(\bm{V}, \bm{\zeta})$,
attained at $\bm{\zeta}_k = \overline{\bm{s}}_k$, and
\begin{equation*}
  \min_{\bm{V} \in \mathcal{A}} \tr(\bm{I}^\star - \bm{I}_{\bm{V}})
  = \min_{\bm{\zeta}}\ \min_{\bm{V} \in \mathcal{A}}\ D(\bm{V}, \bm{\zeta}).
\end{equation*}
For fixed $\bm{\zeta}$, $D$ is affine in $\bm{V}$ and separates over the
cells: the $n$th column of $\bm{V}$ ranges over
$\{\bm{v} \in \R^K : \bm{v} \ge \bm{0},\ \bm{1}_K^\top\bm{v} \le 1\}$, whose
vertices are $\bm{0}$ and $\bm{e}_1, \dots, \bm{e}_K$, and an affine function
attains its minimum over this set at a vertex. So the inner minimum is the
right-hand side of~\eqref{eq:kmeans} before minimizing over $\bm{\zeta}$, and
the binary design of the statement attains it. Finally, if $\bm{\zeta}$ is
optimal and $\bm{V}$ is this binary design, $\bm{\zeta}$ also minimizes
$D(\bm{V}, \cdot)$, so $\bm{\zeta}_k = \overline{\bm{s}}_k$ whenever
$\nu_k > 0$.
\end{proof}

\begin{Proposition}[Photon budget]
\label{prop:budget}
Consider the model~\eqref{eq:photons}--\eqref{eq:readouts}.
\begin{enumerate}
\item[(a)] Under budget (A), $\bm{I}_{\bm{V}} \preceq \bm{I}^\star$, and some
design with $K$ read-outs attains equality if and only if the nonzero scores
$\bm{s}_n$ take at most $K$ distinct values. So, when the score takes more
values, e.g., when it varies smoothly over many cells, every design with $K$
read-outs loses information.
\item[(b)] Let $p = 1$. Under budget (A), there exists an optimal design with binary codes:
each read-out counts all the photons of the cells whose scores lie in an
interval that excludes $0$, and cells with scores near $0$ are
discarded.
\item[(c)] Let $p = 1$. Under budget (B), extra read-outs do not help: a single
binary code on all pixels is optimal, and it counts a level set
$\{n : s_n > t\}$ or $\{n : s_n < t\}$ of the score.
\end{enumerate}
\end{Proposition}

\begin{proof}
(a) By Lemma~\ref{lem:loss}, $\bm{I}^\star - \bm{I}_{\bm{V}}$ is a sum of
positive semidefinite matrices, so $\bm{I}_{\bm{V}} \preceq \bm{I}^\star$. A
positive semidefinite matrix vanishes if and only if its trace does, so, by
Lemma~\ref{lem:kmeans}, some design attains $\bm{I}_{\bm{V}} = \bm{I}^\star$ if
and only if the right-hand side of~\eqref{eq:kmeans} is zero. As $\mu_n > 0$,
this holds if and only if, for some centers, every score $\bm{s}_n$ equals one
of $\bm{0}, \bm{\zeta}_1, \dots, \bm{\zeta}_K$, i.e., if and only if the
nonzero scores take at most $K$ distinct values.

(b) For $p = 1$, $\tr I_{\bm{V}} = I_{\bm{V}}$, so the binary design of
Lemma~\ref{lem:kmeans} maximizes $I_{\bm{V}}$. It sends cell $n$ to read-out
$k$ if $s_n$ is closer to $\zeta_k = \overline{s}_k$ than to the other centers
and to $0$. On the real line, such points form an interval that excludes $0$.

(c) Under budget (B), the read-outs share pixels. We show that sharing
cannot beat giving all the pixels the best code.

\textit{Sharing.} Let $F(\bm{c}) := ((\sum_n c_n\mu_n s_n)^2)/(\sum_n c_n\mu_n) \ge 0$ be the information of a single read-out
that applies a code
$\bm{c} \in [0, 1]^N$ to all the pixels ($F(\bm{c}) := 0$ if
$\sum_n c_n\mu_n = 0$). Under budget (B), read-out $k$ applies the code
$\bm{c}_k := \bm{v}_k/\pi_k \in [0, 1]^N$ to a fraction $\pi_k$ of the pixels
only (we drop read-outs with $\pi_k = 0$). As every pixel group sees the same
light per pixel,
this read-out collects fewer photons, but with the same scores:
its count is $\nu_k = \pi_k\sum_n c_{kn}\mu_n$, while its mean score,
$\overline{s}_k = \sum_n c_{kn}\mu_n s_n/\sum_n c_{kn}\mu_n$
by~\eqref{eq:mean_score}, does not depend on $\pi_k$. So,
by~\eqref{eq:fisher_scores}, read-out $k$ gives
$\nu_k\overline{s}_k^2 = \pi_k F(\bm{c}_k)$, and
\begin{equation*}
  I_{\bm{V}} = \sum_k \pi_k F(\bm{c}_k)
  \le \Big(\sum_k \pi_k\Big)\max_{\bm{c}} F(\bm{c})
  \le \max_{\bm{c}} F(\bm{c}),
\end{equation*}
as $\sum_k \pi_k \le 1$: $K$ read-outs give a weighted average of the
information of single read-outs, with weights that add up to at most one. A
single read-out with the best code on all the pixels, i.e., $K = 1$ and
$\pi_1 = 1$, attains this bound.

\textit{Best code.} A single read-out with a code $\bm{c} \in [0, 1]^N$
satisfies budget (A), so, by (b) with $K = 1$, its best code is binary and
counts the cells whose score is closer to $\zeta = \overline{s}_1$ than to $0$,
i.e., beyond the midpoint $\zeta/2$: the level set $\{n : s_n > \zeta/2\}$ if
$\zeta > 0$, or $\{n : s_n < \zeta/2\}$ if $\zeta < 0$. Intuitively, adding a
few photons with score $s$ to a read-out with mean score $\overline{s}$ changes
its information, $\nu\overline{s}^2$, at the rate
$2s\overline{s} - \overline{s}^2 = \overline{s}(2s - \overline{s})$ per photon,
which is positive if and only if $s$ lies beyond $\overline{s}/2$.
\end{proof}

\begin{remark}[Signed measurements versus photon counts]
Prop.~\ref{prop:budget}(a) contrasts with
Prop.~\ref{prop:separation}(a), where $p$ measurements retain all the
information for any $N$. Signed Gaussian measurements can
span $\range(\bm{B}^{-1}\bm{J})$, whereas a photon count retains only the mean
score of the photons it collects (Lemma~\ref{lem:loss}). So, unless the nonzero
scores take at most $K$ distinct values, the best design quantizes the
scores: by Lemma~\ref{lem:kmeans}, it solves a weighted $k$-means problem with
an extra center at $0$ for the discarded photons, which dynamic programming
solves exactly for $p = 1$~\cite{FisherWD58-OnGroupingForMaximumHomogeneity}.
For $p = 1$, binary codes are optimal (Prop.~\ref{prop:budget}(b)-(c)),
as switching codes are in multiplexing under photon
noise~\cite{Wuttig05-OptimalTransformationsForOpticalMultiplexMeasurementsInThePresenceOfPhotonNoise},
and a micromirror array applies them natively.
\end{remark}

\section{Sensing Laws in Weak Form}
\label{sec:weak}

Propositions~\ref{prop:separation} and~\ref{prop:budget} characterize
information on parameters. Physical laws add two challenges: 1) the
sensitivity $\partial\bm{\mu}/\partial\bm{\theta}$ evolves in time according to the law. Thus, it
depends on the unknown $\bm{\theta}$ and the excitation, and so do the codes
of Prop.~\ref{prop:budget}, which need a model and a guess of
$\bm{\theta}$. 2) The question is often not only what the parameters of a law are,
but also which law holds. Here, we describe a sensor whose read-outs give linear
equations in the coefficients of every candidate law, without a model or a
guess of $\bm{\theta}$. The price is information: its codes split the pixels
and weigh photons by test functions, not by scores.

\subsection{Physical Laws for Liquids}

Consider a system observed through a known projection, e.g., the amplitude
$a(t)$ of one sloshing mode of a liquid, which behaves as a damped
oscillator~\cite{Ibrahim05-LiquidSloshingDynamics}, driven by a known
excitation $u(t)$. Suppose its law is linear
in the state coefficients $\bm{\alpha} = (\alpha_0, \dots, \alpha_L)$ and in
the input coefficients $\bm{\delta} = (\delta_0, \dots, \delta_{L-2})$:
\begin{equation}
  \sum_{d=0}^{L} \alpha_d\, a^{(d)}(t) = \sum_{m=0}^{L-2} \delta_m\,
  u^{(m)}(t)\,,
  \label{eq:law}
\end{equation}
where the superscript $(d)$ denotes the $d$th time derivative. This form
covers viscous and linear viscoelastic liquids, whose memory, e.g., polymer
stress, is a hidden state. %
For a mode with natural frequency $\omega_0$ and damping rate $\gamma$, a
Newtonian liquid gives $L = 2$:
\begin{equation}
  \ddot{a} + 2\gamma\dot{a} + \omega_0^2 a = u.
  \label{eq:newton}
\end{equation}
Replacing the viscous damping by a Maxwell stress $\Pi$ with relaxation time
$\tau$~\cite{Larson99-TheStructureAndRheologyOfComplexFluids}, i.e.,
$\ddot{a} + \omega_0^2 a + \Pi = u$ with $\tau\dot{\Pi} + \Pi = 2\gamma\dot{a}$,
gives $L = 3$ after eliminating $\Pi$:
\begin{equation}
  \tau\dddot{a} + \ddot{a} + (\tau\omega_0^2 + 2\gamma)\dot{a} + \omega_0^2 a = u + \tau\dot{u},
  \label{eq:maxwell}
\end{equation}
which reduces to~\eqref{eq:newton} as $\tau \to 0$. A Burgers stress, with two
relaxations, gives $L = 4$. As in Section~\ref{sec:budget}, the law, its
coefficients, and the known excitation determine $a(t)$ from rest, and thus
$\bm{\mu}(\bm{\theta})$ in~\eqref{eq:photons}; only the measurements are random.

\mypar{Library and candidate laws}
The coefficient of $\ddot{a}$ is nonzero in every law above, so we normalize it
to one, and collect the other terms in the library
$\{a, \dot{a}, \dddot{a}, a^{(4)}, u, \dot{u}, \ddot{u}\}$, with coefficients
\begin{equation}
  \bm{\xi} := (\alpha_0, \alpha_1, \alpha_3, \alpha_4, \delta_0, \delta_1, \delta_2) \in \R^7.
  \label{eq:xi}
\end{equation}
A candidate law is a support $\mathcal{S} \subseteq \{1, \dots, 7\}$, i.e., the
active terms. We consider four nested candidates: inviscid
$\{a, u\}$, Newtonian $\{a, \dot{a}, u\}$, Maxwell
$\{a, \dot{a}, \dddot{a}, u, \dot{u}\}$, and Burgers (all 7 terms).
Identifying the law means finding $\mathcal{S}$ and $\bm{\xi}_{\mathcal{S}}$. In
this law parameterization, each active term has a free coefficient, even though
they can be constrained,
e.g., the Maxwell law has five coefficients $(\alpha_0, \alpha_1, \alpha_3,
\delta_0, \delta_1)$, but $\alpha_3 = \delta_1 = \tau$ [\eqref{eq:maxwell}]. 

\subsection{Measurements as Test Functions}

We fix $L = 4$, the smallest order for which~\eqref{eq:law} covers every candidate law. Following the
modulating-function
method~\cite{Shinbrot57-OnTheAnalysisOfLinearAndNonlinearSystems}
and weak-SINDy~\cite{Messenger21-WeakSINDyForPartialDifferentialEquations}, let
$\psi\,:[t_0,t_1]\to\mathbb{R}$ be a smooth test function that vanishes,
together with its first $L - 1$ derivatives, at $t_0$ and $t_1$.
Multiply~\eqref{eq:law} by $\psi$ and integrate it over $[t_0, t_1]$.
Integration by parts $d$ times moves the derivatives from $a$ (and $u$) to
$\psi$:
\begin{align*}
  \int_{t_0}^{t_1} \psi(t)\,a^{(d)}(t)\, dt =
  (-1)^d \int_{t_0}^{t_1} \psi^{(d)}(t)\,a(t)\, dt\,,
\end{align*}
for $d = 0, \dots, L$, as the boundary terms vanish.
Thus, defining $a[w] := \int w(t)\, a(t)\, dt$, a measurement, and
$u[w] := \int w(t)\, u(t)\, dt$, computed from the known $u(t)$, 
\eqref{eq:law} becomes
\begin{equation}
  \sum_{d=0}^{L} (-1)^d \alpha_d\, a[\psi^{(d)}] = \sum_{m=0}^{L-2} (-1)^m
  \delta_m\, u[\psi^{(m)}]\,.
  \label{eq:weak}
\end{equation}
The modulating-function method and weak-SINDy compute the integrals
$a[\psi^{(d)}]$ in software from sampled data. Here, the sensor computes them.
This has four advantages: 1) no frames and no noisy derivatives are needed; 2)
as $\int \psi^{(d)}\,dt = \psi^{(d-1)}(t_1) - \psi^{(d-1)}(t_0) = 0$ for
$d \ge 1$, constant background light cancels; 3)
no initial conditions are needed, as boundary terms vanish because of $\psi$,
not $a$;
and 4) a slow sensor suffices, as each integral is read once.

\mypar{Matrix form}
For $Q$ test functions $\psi_1, \dots, \psi_Q$, we collect the measurements in
$\bm{Z} \in \R^{Q \times (L+1)}$ and the excitation integrals in
$\bm{H} \in \R^{Q \times (L-1)}$, with entries
\begin{equation}
  Z_{qd} := (-1)^d\, a[\psi_q^{(d)}],
  \qquad
  H_{qm} := (-1)^m\, u[\psi_q^{(m)}],
  \label{eq:ZH}
\end{equation}
for $d = 0, \dots, L$ and $m = 0, \dots, L - 2$, where we index columns from
zero. Hence, \eqref{eq:weak} for all test functions becomes
$\bm{Z}\bm{\alpha} = \bm{H}\bm{\delta}$. 
This is a linear system in the coefficients of~\eqref{eq:xi}. Specifically, 
recall that $\alpha_2 = 1$,
and define
$\bm{G}:=\begin{bmatrix}
  -\bm{z}_0 & -\bm{z}_1 & -\bm{z}_3 & -\bm{z}_4 & \bm{h}_0 & \bm{h}_1 & \bm{h}_2
\end{bmatrix}$,
where $\bm{z}_d$ and $\bm{h}_m$
are the columns of $\bm{Z}$ and $\bm{H}$, and $\bm{b} := \bm{z}_2$.
Then, we have
\begin{align}
\label{eq:bG}
\bm{G}\bm{\xi} = \bm{b}\,,
\end{align}
where $\bm{b}$ and the first four columns of $\bm{G}$ are measured by the
sensor, and the last three are computed from the known excitation $u(t)$. A candidate
law $\mathcal{S}$ uses only the columns $\bm{G}_{\mathcal{S}}$. Without noise,
if these columns are linearly independent, $|\mathcal{S}|$ test functions with
independent rows determine $\bm{\xi}_{\mathcal{S}}$. Nested candidates,
however, can fit the same data, as differentiating a law gives a law of higher
order; e.g., Newtonian data also satisfy
$\dddot{a} + 2\gamma\ddot{a} + \omega_0^2\dot{a} = \dot{u}$. Law selection
must thus prefer the smallest candidate that fits.

\subsection{Realization with a Micromirror Array}
\label{sec:micromirror}

A two-state micromirror array, relayed onto a slow camera, either sends a photon
to the camera or discards it. It therefore applies non-negative
codes $w(t) \in [0, 1]$, and cannot subtract; gray levels are obtained by
switching each mirror within the exposure, i.e., by pulse-width modulation of
binary patterns.

\mypar{A pixel sees a step}
Let a patch of pixels view the meniscus from the side, with columns of $R$
pixels, each of
height $\Delta z$: counting from the bottom of a column, at height $z_0$, pixel
$r = 0, \dots, R - 1$ covers the heights $[z_r, z_r + \Delta z)$, with
$z_r := z_0 + r\Delta z$. In linear sloshing, the surface is a sum of modes,
each a fixed shape times an amplitude that varies in
time~\cite{Ibrahim05-LiquidSloshingDynamics}. We assume that one mode
dominates, e.g., the one excited near its resonance. The surface at
horizontal position $x$ is then at height
$\bar{h} + \ell\,\Upsilon(x)\, a(t; \bm{\theta})$, where $a(t; \bm{\theta})$ is the
amplitude of the mode, i.e., the solution of the law with parameters
$\bm{\theta}$ for the known excitation; $\Upsilon$ is the shape of the mode, set by
the geometry of the vial, with $\max_x |\Upsilon(x)| = 1$; $\bar{h}$ is the height
at rest; and $\ell$ is the largest rise of the surface per unit amplitude. We
assume that the patch is much narrower than the wavelength of the mode and near
a wall, where the mode moves the surface the most and $\Upsilon$ is flat. Then,
$\Upsilon \simeq 1$ over the patch, and the surface is at approximately the same
height in every column: $h(t) = \bar{h} + \ell\, a(t; \bm{\theta})$.
Below the surface, a pixel
sees the liquid, with photon flux $\Phi_{\mathrm{l}}$; above it, the gas, with
flux $\Phi_{\mathrm{g}}$. So, pixel $r$ receives in a time bin $t$
of length $\Delta t$ on average
\begin{equation}
  \mu_{(r,t)} = \Delta t\,\Big(\Phi_{\mathrm{g}}
  + (\Phi_{\mathrm{l}} - \Phi_{\mathrm{g}})\,\varrho\big(h(t) - z_r\big)\Big)
  \label{eq:mu_pixel}
\end{equation}
photons, where $\varrho(u) := \min\{1, \max\{0, u/\Delta z\}\}$ is the
fraction of the pixel covered by liquid, as in the partial-area model of an
edge~\cite{TrujilloPino13-AccurateSubpixelEdgeLocationBasedOnPartialAreaEffect}.
A pixel thus responds to the surface
through a step, not linearly, depending on whether the meniscus
crosses it.

\mypar{A column sees a ramp}
Although~\eqref{eq:mu_pixel} depends nonlinearly on $h(t)$ and thus on $a(t)$,
if we consider a read-out that adds up the photons of a column, we obtain a
linear relation, provided the meniscus stays inside the column, i.e.,
$z_0 \le h \le z_0 + R\Delta z$. Specifically, $\sum_r \varrho(h - z_r) = (h -
z_0)/\Delta z$ is a ramp, giving the number of pixels below the surface. Thus,
taking as cells in the model of Section~\ref{sec:budget} the columns $c$ of the
patch times the time bins $t$, and summing~\eqref{eq:mu_pixel} over the pixels
of column $c$, cell $(c,t)$ receives on average
\begin{align}
  \mu_{(c,t)}(\bm{\theta})
  &= \Delta t\,\Big(R\,\Phi_{\mathrm{g}}
     + (\Phi_{\mathrm{l}} - \Phi_{\mathrm{g}})\,\frac{h(t) - z_0}{\Delta z}\Big)
  \notag\\
  &= R\,\Phi\,\Delta t\,\big(1 + \kappa\, a(t; \bm{\theta})\big)
  \label{eq:mu_vial}
\end{align}
photons, where we used $h(t) = \bar{h} + \ell\, a(t; \bm{\theta})$ and defined
$\Phi := \beta\,\Phi_{\mathrm{l}} + (1 - \beta)\,\Phi_{\mathrm{g}}$ as the mean
flux per pixel of a column at rest, with $\beta := (\bar{h} - z_0)/(R\,\Delta
z)$, the fraction of pixels below the surface at rest; and
$\kappa := (\Phi_{\mathrm{l}} - \Phi_{\mathrm{g}})\,\ell/(R\,\Delta z\,\Phi)$
is the optical contrast, i.e., the relative change of the light of a column per
unit amplitude. This holds for any amplitude, provided the
meniscus stays inside the column, and also with optical blur, which smooths
each step but leaves the ramp linear, as long as the meniscus stays at least the
width of the blur away from the ends of the column.

\mypar{One code}
A code $w(t)$ applied during one exposure to a group of $P$ pixels, made of
$P/R$ whole columns, is a row of $\bm{V}$ with $v_{(c,t)} = w(t)$ for the
columns $c$ of the group and zero elsewhere. By~\eqref{eq:mu_vial}, its
read-out $y$ has mean
\begin{equation}
  \nu = \sum_{c, t} v_{(c,t)}\,\mu_{(c,t)}
  \simeq P\Phi\Big(\int w(t)\,dt + \kappa\, a[w]\Big),
  \label{eq:nu_code}
\end{equation}
where the approximation replaces the sum over time bins by an integral. As
\eqref{eq:mu_vial} does not depend on $c$, all the columns have the same score
in each time bin, $\kappa\,(\partial a/\partial\bm{\theta})/(1 + \kappa\, a)$, so
summing them into one read-out loses no information (Lemma~\ref{lem:loss}) and
saves read-outs and read noise. We can thus also merge the columns of the
patch into a single cell per time bin $t_n$. If the group of read-out $k$ has a
fraction $\pi_k$ of the columns and applies the code $w_k$, then
$v_{kn} = \pi_k w_k(t_n)$, as in budget (B). If $\Upsilon$ varied over the patch, so would the
scores. In that case, information would be preserved only if columns with
equal $\Upsilon(x_c)$ shared a code.

\mypar{Signed integrals from two codes}
To measure $a[\psi]$ for a signed $\psi$, e.g., $\psi = \psi_q^{(d)}$, we write
$\psi = \psi^+ - \psi^-$, with $\psi^\pm \ge 0$, and apply the codes
$w^\pm = \psi^\pm/\|\psi\|_\infty$ to two disjoint groups of $P$ pixels
each, with read-outs $y^+$ and $y^-$ \big[recall from~\eqref{eq:readouts} that
$\nu_k = \mathbb{E}[y_k]$, for measurement $k$\big]. Let
\begin{equation}
  \widehat{a}[\psi]
  := \frac{1}{\kappa}\bigg(\frac{\|\psi\|_\infty}{P\Phi}\,(y^+ - y^-)
     - \int \psi(t)\,dt\bigg),
  \label{eq:ahat}
\end{equation}
where the last term vanishes for $\psi = \psi_q^{(d)}$ with $d \ge 1$, but not
for $d = 0$.

\begin{Lemma}[Weak-form measurements]
\label{lem:weak}
Assume~\eqref{eq:nu_code} holds with equality, and that each read-out has
independent read noise with zero mean and standard deviation
$\sigma_{\mathrm{r}}$. Then, $\widehat{a}[\psi]$ is an unbiased estimate of
$a[\psi]$ with variance
\begin{equation*}
  \mathrm{Var}\big(\widehat{a}[\psi]\big)
  = \frac{\|\psi\|_\infty^2\,(\nu^+ + \nu^- + 2\sigma_{\mathrm{r}}^2)}{(\kappa P\Phi)^2},
\end{equation*}
where $\nu^\pm$ are the means of $y^\pm$, and estimates on disjoint pixels or
exposures are independent. Hence, replacing every $a[\psi_q^{(d)}]$
in~\eqref{eq:ZH} by its estimate gives $\widehat{\bm{Z}} = \bm{Z} + \bm{E}$,
where $\bm{E}$ has independent zero-mean entries with known variances.
\end{Lemma}

\begin{proof}
By~\eqref{eq:nu_code}, $\nu^\pm = P\Phi(\int w^\pm dt + \kappa\, a[w^\pm])$.
As $w^+ - w^- = \psi/\|\psi\|_\infty$ and $a[\cdot]$ is linear,
$\mathbb{E}[y^+ - y^-] = (P\Phi/\|\psi\|_\infty)(\int\psi\,dt + \kappa\,a[\psi])$,
and solving for $a[\psi]$ shows that $\widehat{a}[\psi]$ is unbiased. The
read-outs $y^\pm$ count the photons of disjoint cells, so they are independent,
with variances $\nu^\pm + \sigma_{\mathrm{r}}^2$ (Poisson plus read noise);
scaling by $\|\psi\|_\infty/(\kappa P\Phi)$ gives the variance. The same
argument shows that estimates on disjoint pixels or exposures are independent.
\end{proof}

The variance is known from the photon counts, as $y^\pm$ estimate $\nu^\pm$. In
the simulations, we replace $\nu^\pm$ by their background values, $a = 0$
in~\eqref{eq:nu_code}, which changes the variance by less than $0.1\%$.
Only the background $P\Phi$ must be known: an unknown contrast $\kappa$ scales
every measurement in $\bm{Z}$ equally, which~\eqref{eq:bG} absorbs into the
excitation coefficients $\bm{\delta}$.

\mypar{Many codes per exposure}
Different pixel groups apply different codes in parallel, so one exposure of a
slow camera yields many integrals at once (Fig.~\ref{fig:cells}, right).

\begin{remark}[Cost of the weak form]
\label{rem:weakcost}
An exposure with $C$ signed codes splits the patch into $2C$ groups, i.e.,
budget (B) with $\pi_k = 1/(2C)$. Weak-form codes are thus a design $\bm{V}$ of
Section~\ref{sec:budget}, and~\eqref{eq:fisher_poisson} gives their Fisher
information, which can thus be compared with that of other designs.
This design suits the weak form, but has two costs: by
Prop.~\ref{prop:budget}(c), splitting the pixels among codes never adds
information on a scalar parameter; and each code merges photons whose scores
differ, weighting them by a test function rather than grouping them by score,
which loses information by Lemma~\ref{lem:loss}. Level-set codes, in contrast,
are binary and use all pixels. Reading the discarded arm with a second camera
could only add information, as it moves the design from budget (B) toward
budget (A).
\end{remark}

\subsection{Algorithm for Law Selection}

\mypar{Errors in variables}
Let $\widehat{\bm{b}}$ and $\widehat{\bm{G}}$ be $\bm{b}$ and $\bm{G}$
in~\eqref{eq:bG} with $\widehat{\bm{Z}}$ in place of $\bm{Z}$. By
Lemma~\ref{lem:weak}, $\widehat{\bm{b}}$ and the first four columns of
$\widehat{\bm{G}}$ are noisy, with known variances, whereas $\bm{H}$ is exact.
For a candidate $\mathcal{S}$, let $\widehat{b}_q$ and $\widehat{\bm{g}}_q^\top$
be the $q$th rows of $\widehat{\bm{b}}$ and $\widehat{\bm{G}}_{\mathcal{S}}$, and let
$\bm{\Sigma}_q := \mathrm{Cov}(\widehat{\bm{g}}_q)$ and
$\bm{\sigma}_q := \mathrm{Cov}(\widehat{\bm{g}}_q, \widehat{b}_q)$, which are
known. The residual
$r_q := \widehat{b}_q - \widehat{\bm{g}}_q^\top\bm{\xi}_{\mathcal{S}}$ has
variance
$\varsigma_q^2 := \mathrm{Var}(\widehat{b}_q) - 2\bm{\xi}_{\mathcal{S}}^\top\bm{\sigma}_q
+ \bm{\xi}_{\mathcal{S}}^\top\bm{\Sigma}_q\bm{\xi}_{\mathcal{S}}$, which depends on
the coefficients, and ordinary least squares is biased, as
$\mathbb{E}[\widehat{\bm{g}}_q\widehat{\bm{g}}_q^\top] = \bm{g}_q\bm{g}_q^\top + \bm{\Sigma}_q$ for $\bm{g}_q := \mathbb{E}[\widehat{\bm{g}}_q]$.
We therefore solve the weighted normal equations corrected for the noise
covariances~\cite{Soderstrom18-ErrorsInVariablesMethodsInSystemIdentification},
\begin{equation}
  \sum_q \frac{\widehat{\bm{g}}_q\widehat{\bm{g}}_q^\top - \bm{\Sigma}_q}{\varsigma_q^2}\,
  \bm{\xi}_{\mathcal{S}}
  = \sum_q \frac{\widehat{\bm{g}}_q\widehat{b}_q - \bm{\sigma}_q}{\varsigma_q^2},
  \label{eq:eiv}
\end{equation}
whose sums have the expectations of their noiseless counterparts. We start with
$\varsigma_q = 1$, update $\varsigma_q$ from the previous estimate, and repeat
five times. If the matrix on the left is not numerically positive definite (smallest eigenvalue
below $10^{-10}$ times the largest, with the $d$th derivatives scaled by $\omega_0^{-d}$; a rough
frequency suffices, as $105$\,Hz gives the same success rates), we
drop the corrections $\bm{\Sigma}_q$ and $\bm{\sigma}_q$, i.e., we solve a
weighted least-squares problem. This is common for the larger candidates: in the
simulations of Section~\ref{sec:sim}, it happens in nearly all the Burgers fits
to the read-outs of the weak-form codes.

\mypar{Law selection}
We split the test functions into three folds, fit each candidate on two, and
score it by $\sum_q r_q^2/\varsigma_q^2$ on the third, summed over the three
folds, plus a fixed penalty of $5$ per active term, i.e., best-subset selection
with an $\ell_0$ penalty. If a candidate holds, each $r_q/\varsigma_q$ has
zero mean and unit variance at the true coefficients; a missing term leaves systematic residuals that
inflate the score, whereas extra terms do not lower it on held-out data, so the
penalty favors the smallest candidate that fits; penalties of $2.5$ and $10$
change the success rates of Section~\ref{sec:sim} by less than $0.04$. We select the candidate with the lowest score, and
refit it on all test functions. Its class is viscous (Newtonian) or
viscoelastic (Maxwell, Burgers); selecting the inviscid law counts as an error. We use the same
library, estimator, folds, and penalty for every sensing method, so that
differences arise only from the measurements.

\section{Simulation: Viscous or Viscoelastic?}
\label{sec:sim}

Image-optimal measurements can lose information in two ways: by discarding directions in
which the scene varies little (Section~\ref{sec:separation}), and by splitting the light among
codes (Section~\ref{sec:budget}). Section~\ref{sec:fisher} tests the second;
Fig.~\ref{fig:separation} illustrates the first.

\begin{figure*}[t]
  \centering
  \begin{pspicture}(18.15,4.43)
    \rput[lb](0,0.68){\includegraphics{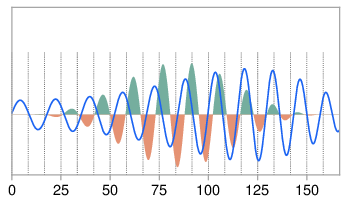}}
    \rput[lb](6.1,0.68){\includegraphics{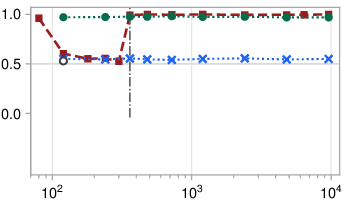}}
    \rput[lb](12.2,0.68){\includegraphics{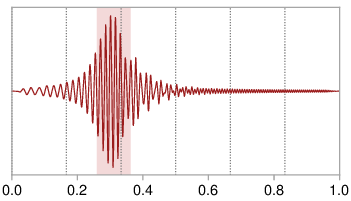}}
    \rput[lt](0.2,4.43){\figaxis{Code weight and response (normalized)}}
    \rput[b](2.98,0.38){\figaxis{Time within one $6$\,fps exposure (ms)}}
    \rput[b](2.98,0){\footnotesize (a) One integral computed by the sensor}
    \rput(0.35,3.78){\figkeybox{fillstyle=solid,fillcolor=figcodep,linecolor=figcodep}{code $+$ (pixels A)}}
    \rput(3.1,3.78){\figkeybox{fillstyle=solid,fillcolor=figcodem,linecolor=figcodem}{code $-$ (pixels B)}}
    \rput(0.29,3.5){\figkeyline{figblue}{linewidth=0.6pt}{response}}
    \rput(3.04,3.5){\figkeyline{figgrey}{linestyle=dotted,dotsep=1pt,linewidth=0.5pt}{$120$\,fps frames}}
    \rput[lt](6.12,4.43){\figaxis{Success rate}}
    \rput[b](9.24,0.38){\figaxis{Read-outs}}
    \rput[b](9.24,0){\footnotesize (b) Viscous or viscoelastic?}
    \rput[l](8.38,2.5){\figtext{black!65}{Nyquist ($360$\,fps)}}
    \rput(6.75,1.9){\figkey{figgreen}{linestyle=dotted,dotsep=1pt}{*}{weak-form codes}}
    \rput(6.75,1.62){\figkey{figblue}{linestyle=dotted,dotsep=1pt}{x}{fixed lock-in}}
    \rput(9.55,1.9){\psdot[linecolor=black,fillcolor=white,dotsize=3.2pt,dotstyle=o](0.25,0)\rput[l](0.62,0){\figtext{black}{random codes}}}
    \rput(9.55,1.62){\figkey{figred}{linestyle=dashed,dash=3pt 1.5pt}{square*}{1-px video}}
    \rput[lt](12.4,4.43){\figaxis{$\partial a/\partial\tau$ (normalized)}}
    \rput[b](15.18,0.38){\figaxis{Time (s)}}
    \rput[b](15.18,0){\footnotesize (c) Sensitivity to the relaxation time}
    \rput[l](14.65,3.62){\psframebox*[framesep=0.6pt]{\figtext{figred}{$80\%$ of its energy}}}
  \end{pspicture}
  \caption{Simulation: a shaken liquid. (a) In one exposure of a $6$\,fps
    camera, one group of pixels applies the positive part of a chirp-matched test
    function (green) and another group its negative part (orange), as
    non-negative micromirror codes; blue: response $a(t)$; dotted lines: frames of $120$\,fps video. (b) Fraction of trials ($1000$ per
    law) in which the weak-form estimator selects the right class, viscous or
    viscoelastic, versus the number of read-outs; codes need
    at least $120$ read-outs. Video solves the same linear equations, but
    computes their integrals from its frames, which aliasing corrupts below $360$
    read-outs, the Nyquist rate. A value of $0.5$ is chance,
    as is always choosing the same class.
    (c) Sensitivity of the
    response to the relaxation time $\tau$ over the whole record ($T = 1$\,s, six
    exposures): a brief burst,
    as the mode rings at its resonance (about $64$\,Hz) just after the sweep
    passes it; the shaded band holds $80\%$ of its energy, while the sweep crosses
    $69$--$84$\,Hz; dotted lines mark the exposures.}
  \label{fig:coded}
\end{figure*}
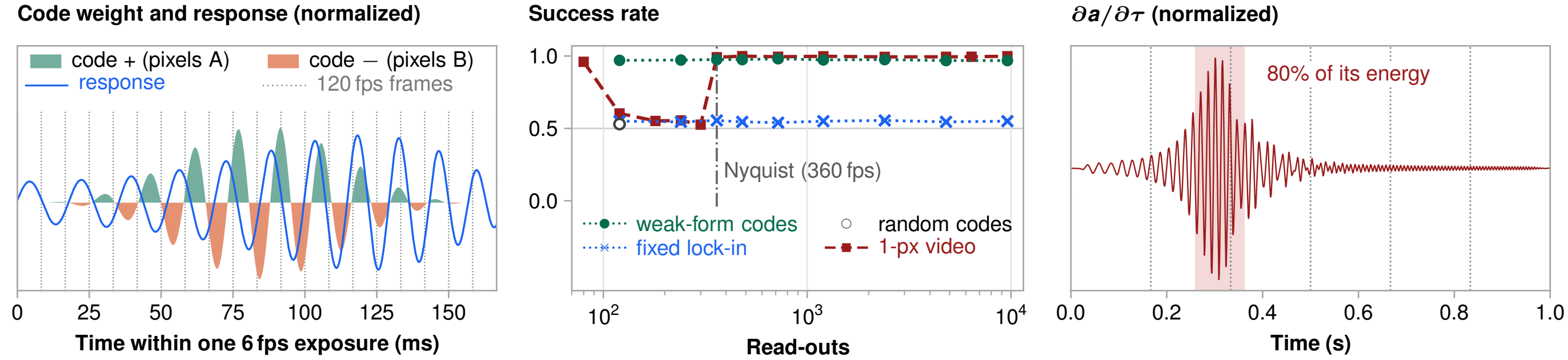

\subsection{Setup}
\label{sec:setup}

\mypar{Liquid and excitation}
With illustrative values, a capillary-gravity mode with natural frequency
$\omega_0 = 2\pi \cdot 60$\,rad/s, i.e., a resonance near $60$\,Hz, and damping rate
$\gamma = 50$\,s$^{-1}$ obeys either the Newtonian law~\eqref{eq:newton}, if it
is viscous, or the Maxwell law~\eqref{eq:maxwell}, if it is viscoelastic, with
$\tau = 3$\,ms. The Deborah number $\tau\omega_0 \simeq
1.13$ is thus close to one, where memory shows the most. There, memory changes both how fast the mode decays and the frequency at which it
rings: its damping drops from $\gamma$ to $\gamma/(1 + \tau^2\omega_0^2) \simeq
22$\,s$^{-1}$, and its resonance rises from about $59$ to $64$\,Hz. The mode is driven for
$T = 1$\,s by a linear chirp sweeping $30$--$180$\,Hz, i.e., with phase
$\varphi(t) = 2\pi(30\,t + 75\,t^2)$, and with $\sin^2$ ramps of $50$\,ms at both ends. We multiply its amplitude at each instantaneous frequency $\omega$ by
$|\omega_0^2 - \omega^2 + 2\mathrm{j}\gamma\omega|$, the inverse of the gain of the
viscous liquid, so that the steady response of that liquid has roughly constant
amplitude.
Video of the response must thus be sampled above $360$\,fps to be above the
Nyquist rate. We integrate both laws with an adaptive Runge-Kutta
solver (DOP853, relative tolerance $10^{-10}$), sample them on a $10$\,kHz
grid, and divide both responses, and the excitation, by a common factor so that
the larger peak of $|a|$ is $1$.

\mypar{Sensor budget}
Every method observes the same $60 \times 60$-pixel patch of one vial, with
$\Phi = 10^6$ detected photons/s/pixel, contrast $\kappa = 0.35$, shot noise
(Gaussian, as all counts are large),
and Gaussian read noise with a standard deviation of $5$ electrons (one per
detected photon) per read-out. The meniscus stays inside
the patch, whose columns move alike, so~\eqref{eq:mu_vial} holds, and every
read-out sees the same light per pixel. We compare methods by the
number of read-outs, i.e., of values digitized, the bottleneck of slow
cameras.

\mypar{Weak-form codes}
We split the record into $6$ consecutive windows of length $T_{\mathrm{w}}$,
one per exposure of a $6$\,fps camera. In the window starting at $t_0$, we use
two test functions,
$\psi_q(t) = b(t)\cos(\varphi(t) + \phi_q)$ with $\phi_q \in \{0, \pi/2\}$,
where $b(t) \propto (t - t_0)^4(t_0 + T_{\mathrm{w}} - t)^4$ is a bump on the
window. These codes are matched to the
frequency that the chirp excites in each window, and $\psi_q$ and its first three
derivatives vanish at the window ends, as the Burgers law ($L = 4$) requires.
Each of the $Q = 12$ test functions needs derivatives of orders $0$ to $4$, i.e.,
$10$ signed codes per exposure, each read by two groups of $180$ pixels (3
columns) each, one for its positive and one for its negative part. Fig.~\ref{fig:coded}(a) shows
the two parts of one code versus time, with the response that they weigh. This gives $12
\times 5 \times 2 = 120$ read-outs. The $20$ groups of an exposure thus tile the
$3600$ pixels of the patch, and the camera gives $20$ read-outs per exposure,
i.e., $120$ per second: as many as single-pixel video at $120$\,fps
(Fig.~\ref{fig:coded}(a), dotted lines). The three folds of the law selection are
windows $1$ and $4$, $2$ and $5$, and $3$ and $6$. For larger budgets, we split each exposure
into shorter ones, which keeps the total light fixed and only adds read noise.

\mypar{Baselines}
Under the same patch, light, noise, library, and selection rule, we compare:
1) \textit{fixed lock-in codes}: $12$ test functions, each a bump over the whole
record times a sinusoid, with $6$ fixed frequencies ($42.5$ to $167.5$\,Hz, in steps of
$25$\,Hz) and two phases, as in correlation image
sensors~\cite{Ando09-AnExactDirectMethodOfSinusoidalParameterEstimationDerivedFromFiniteFourierIntegral}.
Their $60$ signed codes run at the same time, in one exposure of $1$\,s, so each of the
$120$ groups has $30$ pixels, i.e., half a column, for which we assume that~\eqref{eq:mu_vial} still
holds; the folds pair the frequencies as they pair the windows above, and larger budgets
split the record into more exposures;
2) \textit{random codes}: the bumps of the weak-form codes, on the same $6$
windows, times a sum of $6$ sinusoids with uniform random frequencies in the band and
phases, and Gaussian amplitudes, drawn anew for each test function ($5$ draws of all the codes); and
3) \textit{ideal single-pixel video}: all $3600$ pixels binned losslessly into
one value per frame, exposed for its whole duration, with $K$ frames for $K$ read-outs, and the same weak-form
equations, i.e., the same test functions, library, and
estimator~\eqref{eq:eiv}, but with each integral computed from the frames by a
Riemann sum rather than optically. We also average the known excitation over each frame, so
that both sides of~\eqref{eq:bG} have the same blur; this helps video, whose accuracy with
$360$ read-outs would otherwise drop from $0.99$ to $0.50$. We run $1000$ trials per law and budget, with budgets from $80$ to $9600$
read-outs. For the Maxwell liquid, we also estimate $\tau$, the coefficient of $\dddot{a}$, by fitting the
Maxwell law whichever law is selected, so that the error on $\tau$ measures
estimation alone.

\subsection{Results with the Weak-Form Estimator}
\label{sec:weakresults}

\begin{table}[t]
  \centering
  \caption{Weak-form estimator: fraction of $1000$ trials per liquid with the
    right law or class, and median relative error of $\tau$ ($\uparrow$: higher
    is better; $\downarrow$: lower is better). Both: average over the two liquids; for the
    Newtonian one, the right class is the right law. Random codes: mean of $5$ draws.}
  \label{tab:results}
  \footnotesize
  \setlength{\tabcolsep}{2.0pt}
  \begin{tabular}{@{}lrccccr@{}}
    \toprule
     & & Both & Newtonian & \multicolumn{3}{c@{}}{Maxwell} \\
    \cmidrule(lr){3-3}\cmidrule(lr){4-4}\cmidrule(l){5-7}
    Method & Read-outs & Class $\uparrow$ & Law $\uparrow$ & Class $\uparrow$ & Law $\uparrow$ & $\tau$ err. $\downarrow$ \\
    \midrule
    Weak-form codes            & $120$  & $0.97$ & $0.94$ & $1.00$ & $0.66$ & $15\%$ \\
    Lock-in codes        & $120$  & $0.55$ & $0.94$ & $0.16$ & $0.14$ & $100\%$ \\
    Random codes & $120$  & $0.53$ & $0.80$ & $0.25$ & $0.22$ & $99\%$ \\
    $1$-px video               & $120$  & $0.60$ & $0.21$ & $1.00$ & $0.93$ & $2.8\%$ \\
    $1$-px video               & $360$  & $0.99$ & $0.98$ & $1.00$ & $1.00$ & $1.1\%$ \\
    \bottomrule
  \end{tabular}
\end{table}

Fig.~\ref{fig:coded}(b) shows the fraction of trials in which each method selects the right
class (the higher, the better; $0.5$ is chance), versus the number of read-outs (the
lower, the better). Table~\ref{tab:results} details it for each liquid,
with the fraction of trials with the right law and the error on $\tau$ (the lower, the better).

In Fig.~\ref{fig:coded}(b), weak-form codes select the right class in about $97\%$ of trials for
every budget, whereas lock-in codes stay at $55\%$, and random codes are at $53\%$. Video
is above $98\%$ from $360$ read-outs on, but at $53$--$60\%$ from $120$ to $300$. Table~\ref{tab:results}
shows where the errors come from: lock-in and random codes miss the elasticity of most
Maxwell liquids, with errors on $\tau$ of about $100\%$, against $15\%$ for weak-form
codes, whereas video with $120$ frames takes most Newtonian liquids for viscoelastic, although
its error on $\tau$ when the law is given is low ($2.8\%$). We
draw three conclusions:

\textit{1) What each code integrates makes the difference.} With the same number of
read-outs, light, and selection rule, only the codes matched to the chirp tell the two classes apart.
The exact law is harder: weak-form codes select the
Maxwell law in $66\%$ of Maxwell trials, and the Burgers law otherwise.

\textit{2) Video with the weak form needs the Nyquist rate.} Below it, aliasing folds the
sweep onto different frequencies, so the accuracy varies erratically with the frame rate, and the
success at $80$ read-outs is accidental. Above it, video succeeds, with the lowest
error on $\tau$, about $1\%$. This video is, however, optimistic: binning a whole patch into one
value per frame amounts to a photodiode per vial, which cannot serve many vials
at once nor resolve laws that vary in space.

\textit{3) Weak-form codes are limited by light, not by read-outs.} Their
accuracy does not improve from $120$ to $9600$ read-outs, as extra
read-outs only split the same photons into more values.

\subsection{Results with the Optimal Codes}
\label{sec:fisher}

Weak-form codes need no guess of the parameters, but they do not maximize the
information. We now test the codes that do, the level-set codes of
Prop.~\ref{prop:budget}(c), on the Maxwell liquid of Section~\ref{sec:setup}. As the
proposition concerns a scalar parameter, we assume that only the relaxation time $\tau$ is
unknown. Fig.~\ref{fig:coded}(c) shows the sensitivity of the response to $\tau$ versus time:
$80\%$ of its energy lies within $0.1$\,s, mostly in the second exposure. That is, $\tau$
leaves a brief trace.

\mypar{Level-set codes}
In each of the $6$ exposures, all the pixels apply the same binary code, so the camera
gives $6$ read-outs. The cells are the time bins $t_n$ of the $10$\,kHz grid, and,
from~\eqref{eq:mu_vial}, their scores are
\begin{equation}
  s_n = \frac{\partial\log\mu_n}{\partial\tau}
  = \frac{\kappa}{1 + \kappa\, a(t_n; \tau)}\,\frac{\partial a(t_n; \tau)}{\partial\tau}\,,
  \label{eq:score_tau}
\end{equation}
where we compute the derivative by solving the Maxwell law for two values of $\tau$
that differ by $0.02\%$. In each exposure, we sort the time bins by score. For every
threshold, we compute the information $\nu\overline{s}^2$ of the read-out that counts only
the bins with scores above it, or only those with scores below it, and keep the best
code. As the scores depend on $\tau$, the design needs a guess of it; we use the
true value, $\tau = 3$\,ms, and wrong ones.

\mypar{Baselines}
\textit{Image-optimal codes} are the first $1$, $2$, $5$, or $10$ principal components, in
each exposure, of the responses of $1000$ liquids that differ only in $\tau$, drawn from
$[0.3, 30]$\,ms (log-uniform). As they take negative values, each is
applied by two groups of pixels, as the weak-form codes are, which gives two read-outs per
code. \textit{Single-pixel ($1$-px) video} counts all the photons of each frame, without codes. We
also include the weak-form codes of Section~\ref{sec:setup}.

\mypar{Metric}
We compute the information on $\tau$ in the read-outs,
$\sum_k \nu_k^2\overline{s}_k^2/(\nu_k + \sigma_{\mathrm{r}}^2)$,
i.e., \eqref{eq:fisher_scores} with the variance $\sigma_{\mathrm{r}}^2 = 25$ of the read
noise, and report it as a percentage of $I^\star = \sum_n \mu_n s_n^2$, the information in
all the photons. It is always evaluated at the true $\tau$.

\begin{table}[t]
  \centering
  \caption{Percentage of the information on $\tau$ that each method retains,
    when only $\tau$ is unknown ($\uparrow$: higher is better).}
  \label{tab:fisher}
  \footnotesize
  \setlength{\tabcolsep}{5pt}
  \begin{tabular}{@{}lrr@{}}
    \toprule
    Method & Read-outs & Information $\uparrow$ \\
    \midrule
    Level-set codes, designed at the true $\tau$ & $6$ & $46.3\%$ \\
    \quad designed at $0.8\,\tau$  & $6$ & $41.0\%$ \\
    \quad designed at $1.25\,\tau$ & $6$ & $39.6\%$ \\
    \quad designed at $0.5\,\tau$  & $6$ & $19.3\%$ \\
    \quad designed at $2\,\tau$    & $6$ & $12.4\%$ \\
    \quad designed at random in $[0.3, 30]$\,ms (median) & $6$ & $6.9\%$ \\
    \midrule
    Image-optimal codes, $1$ per exposure & $12$  & $8.7\%$ \\
    Image-optimal codes, $2$ per exposure & $24$  & $12.3\%$ \\
    Image-optimal codes, $5$ per exposure & $60$  & $5.5\%$ \\
    Image-optimal codes, $10$ per exposure & $120$ & $2.8\%$ \\
    \midrule
    $1$-px video, $6$ frames   & $6$   & $0.06\%$ \\
    $1$-px video, $120$ frames & $120$ & $35.1\%$ \\
    $1$-px video, $360$ frames & $360$ & $89.1\%$ \\
    Weak-form codes     & $120$ & $1.4\%$ \\
    \bottomrule
  \end{tabular}
\end{table}

\mypar{Results}
Table~\ref{tab:fisher} shows the number of read-outs of each method (the lower, the
better) and the percentage of the information on $\tau$ that it retains (the higher, the better).
With $6$ read-outs, level-set codes designed at the true $\tau$ retain $46.3\%$, and video
$0.06\%$; video retains more only with $360$ frames. Image-optimal codes retain at most $12.3\%$,
with $2$ codes per exposure. Level-set codes designed at a wrong $\tau$ retain about $40\%$ if it is
$20$--$25\%$ off, but only $12$--$19\%$ if it is a factor of two off. We draw three conclusions:

\textit{1) The mask makes the difference.} With the same camera, light, and number of
read-outs, level-set codes retain nearly half of the information, and video almost none. Without
codes, each read-out sums photons with positive and negative scores, which
cancel, as Lemma~\ref{lem:loss} predicts.

\textit{2) Splitting the light is what costs image-optimal codes.} As only $\tau$ varies across
these liquids, their principal components do follow it (Remark~\ref{rem:prior}): as signed
measurements without a photon budget, $2$ per exposure would retain $84\%$ of the information.
But their signs require splitting the pixels, so each code receives less light, and beyond
$2$ codes per exposure, adding codes lowers the information. Weak-form codes also split the pixels,
and retain even less: this is the price of not needing a guess, or the law.

\textit{3) Level-set codes need a good guess of $\tau$.} If only its range is known, they retain
less than the best image-optimal codes. A first measurement, e.g., with weak-form codes, whose
error on $\tau$ is $15\%$ (Table~\ref{tab:results}), can provide the guess.

\section{Discussion and Limitations}
\label{sec:discussion}

\mypar{What the theory does not yet cover}
Proposition~\ref{prop:separation} requires a sensitivity that does not depend on
the parameters and, in part (c), a stationary scene and a parameter that varies
little across scenes (Remark~\ref{rem:prior}). A brief trace is not enough: it must also spread over
directions in which the scene varies little. This holds for a sharp surface in an image, but less so
if it is blurred, and not for the trace of $\tau$ over time
(Fig.~\ref{fig:coded}(c)), which is brief but oscillates near the resonance, where the
motion of the liquid varies the most.
Proposition~\ref{prop:budget} and Lemma~\ref{lem:kmeans} characterize the optimal codes under a
photon budget for a scalar parameter and for the trace of the information, respectively, but not
for the information on one parameter when others are unknown. In practice, the natural frequency
and the damping rate are also unknown, and as their effects can resemble that of $\tau$,
less information on $\tau$ remains. Also, for laws, the scores depend on the
unknown parameters and on the excitation, so optimal codes need a guess, which
calls for sequential design. Finally, the simulations with weak-form codes select among
nested laws, whereas the propositions concern estimation. An open question is how many designed measurements identify a law with $k$
active terms out of $M$; without noise, we conjecture that $2k$ weak-form
equations generically suffice to find the law, taken as the one of lowest order
among those with $k$ terms that fit, since the time derivative of a law can have
as many terms as the law itself. This would be the analog of the roughly $2k$ samples that determine
$k$ decaying exponentials~\cite{Vetterli02-SamplingSignalsWithFiniteRateOfInnovation}.
With noise, matching bounds in the spirit of sparse support
recovery would give a single figure of merit for a design.

\mypar{What the simulations do not yet cover}
Slowing every time scale by $10\times$, and dimming the light by as much, gives
the same results at $0.6$\,fps.
The liquid simulation uses one mode with a known spatial projection, small
amplitudes where the laws are linear, and an idealized optical model, in which
every read-out responds as whole columns of the patch do. Real
liquids add surface films, wall friction, and nonlinearity at larger
amplitudes, and real micromirror arrays add switching-rate limits, fill factor,
and stray light. Also, as the damping of a sloshing liquid depends on its
viscosity only through the ratio to its
density~\cite{Case57-DampingOfSurfaceWavesInAnIncompressibleLiquid}, reading
the viscosity itself requires an external reference, such as the density of the
liquid. Estimating the parameters from the read-outs of level-set codes, which requires a
nonlinear fit, also remains to be done. Experiments with a coded camera and reference rheometry are the natural next
step.

\section{Conclusion}

We showed that measuring for physical parameters and laws differs from
measuring for images. We computed in closed form the fraction of
the information on a local parameter that $K$ image-optimal measurements
retain, which is below $K/N$ while the parameter varies less than the modes the image
keeps. Under the photon budget of a micromirror camera, we showed that
information is lost exactly where a read-out merges photons with different
scores or discards informative photons, so the best codes are binary level sets of the score. In a simulated
shaken liquid of which only the relaxation time was unknown, such codes, if designed at its true value,
retained $46\%$ of the information on it with $6$ read-outs, against $0.06\%$ for $6$ video frames and at most
$12\%$ for image-optimal codes. Codes that integrate the weak form of the law told viscous from viscoelastic
liquids in $97\%$ of trials with $120$ read-outs, against $55\%$ and $53\%$ for fixed and random
codes. We believe these results are a first
step toward a theory of which measurements, and how many, it takes to identify a
law.

\printbibliography

\end{document}